\documentclass{aa}  

\usepackage{natbib}
\usepackage{graphicx}
\usepackage[colorlinks=true, citecolor=blue, linkcolor=black, urlcolor=black]{hyperref}
\usepackage{txfonts}
\usepackage{lipsum}
\usepackage{subcaption}         
\usepackage{lscape}             
\usepackage{placeins}           

\newcommand{\cB}{\mathcal{B}}
\newcommand{\cC}{\mathcal{C}}

\newcommand{\cF}{\mathcal{F}}
\newcommand{\cH}{\mathcal{H}}

\newcommand{\cI}{\mathcal{I}}
\newcommand{\cK}{\mathcal{K}}
\newcommand{\cM}{\mathcal{M}}
\newcommand{\cS}{\mathcal{S}}

\newcommand{\vv}[1]{\mathbf{#1}}

\allowdisplaybreaks

\begin{document}

   \title{Eclipse timing variations in coplanar compact triple systems}

   \author{S{\l}awomir Breiter\inst{1}
        \and David Vokrouhlick\'y\inst{2}}

   \institute{Astronomical Observatory Institute, Faculty of Physics and Astronomy, Adam Mickiewicz
              University, S{\l}oneczna 36, PL60-286 Pozna\'{n}, Poland\\
              \email{breiter@amu.edu.pl}
         \and Institute of Astronomy, Charles University, V Hole\v{s}ovi\v{c}k\'{a}ch 2,
              CZ-18000 Prague 8, Czech Republic\\
              \email{vokrouhl@cesnet.cz}}

   \date{Received \today}

  \abstract
   {Spaceborne photometric surveys have helped discover and accurately characterize 
   compact triple star systems. The unusually strong interaction challenges the
   analytical methods used to describe their dynamics.}
   {We present a novel approach for analytically computing eclipse timing variations (ETVs) 
   of a binary in compact triples. Restricting ourselves to the case of coplanar systems with 
   moderately low eccentricity of the eclipsing binary, our aim was to achieve high precision
   in their analytical formulation.} 
   {Following the results in our earlier work, where we developed the Lie-Hori algorithm of the
   three-body Hamiltonian normalization, we used the associated generating function to 
   characterize periodic terms in eclipse epochs. The resulting ETVs are provided in power 
   series of two independent parameters: (i) the eccentricity ($e_1$) of the binary 
   orbit and (ii) the quadrupole coupling parameter ($A_{\rm Q}$) of its interaction with 
   the third star. The use of mean rather than osculating orbital elements 
   allowed us to suitably separate the short-period variations (orbital timescales $P_1$ and 
   $P_2$) and the secular variations (timescales of periapse precessions).}
   {We determined the analytical formulae for ETVs up to the order three level in
   $e_1$ and up to order two in 
   $A_{\rm Q}$ (providing also a general algorithm allowing higher-order terms in 
   each parameter to be reached). At low orders, our results recover the classical ETV terms from 
   previous literature. Those arising from a nonlinear quadrupole coupling between the 
   inner and outer orbits are new. The analytical formulation of the ETVs should be 
   complemented with the numerical integration of the secular model. The so far
   underappreciated role of the nonlinear part of the longitude in the orbit of the
   eclipsing binary is an integral component of our approach. We validated our results
   using synthetic triple systems.}
   {Although we obtained a generally good agreement between the synthetic ETVs and our 
   theory, persisting differences point to the need to include even higher-order couplings
   between inner and outer orbits in future work.}

   \authorrunning{S. Breiter \& D. Vokrouhlick\'y}

   \maketitle

\nolinenumbers

\section{Introduction}
The motion of stars gravitationally bound in a triple configuration constitutes a
fairly general setup of the three-body problem, which has been analyzed since
the dawn of modern mechanics in the 17th century. Observing a similarity between
the planetary satellite problem and motion in stellar triples, namely a
hierarchical arrangement in a binary and a sufficiently distant companion,
inspired Ernest Brown in the mid 1930s to borrow classical methods of
perturbation theory, long practiced to describe the motion of planets
and satellites in the Solar System, and apply them to the stellar context
\citep{brown1936a,brown1936b,brown1936c}. However, it still took decades after
Brown's analysis to finally reach the situation when astronomical observations
would reveal changes in stellar triple systems that could be attributed to the
interaction between the inner binary and the orbits of the outer component.
Things started to change in the 1960s and 1970s, and theorists responded with
more thorough analyses \citep[e.g.,][]{har1968,har1969,sod1975,ms1979,sod1982,sod1984}.

As more information became available from ground- and space-based survey 
programs, the overall population characteristics of multiple star systems 
(including triples) were revealed \citep[e.g.,][and references therein]{toko2021,toko2025}.
Highly compact systems were discovered up to certain limits in the 
parameter space defined by the outer and inner orbit period ratio, 
eccentricities of the outer and inner orbits, and mutual inclination 
of their orbital planes \citep[e.g.,][]{borko2025}. Studies of the 
long-term dynamical stability of stellar triples were developed to 
explain the results \citep[e.g.,][]{ek1995,ma2001}. The long-term 
dynamical evolution of these systems also had profound implications 
on the consideration of their formation channels \citep[e.g.,][]{ft2007,toko2021}. 
The need to describe the orbital evolution of multiple systems up to the 
stability limit, in particular those with high compactness, and 
understanding the role of Kozai-Lidov cycles motivated further 
improvements in a perturbative description of the secular dynamics 
\citep[e.g.,][]{bv2015,naoz2016,will2017,will2021,tre2023,cw2024,cw2025,lei2025}.

In parallel with analyses of the long-term dynamics, modern astronomical 
observations also require detailed descriptions of the short-term dynamics 
of triple systems, namely, on timescales defined by periods of the inner 
binary and outer star. This is because the current accuracy of the data 
is often enough to reveal these short-term perturbations 
\citep[e.g.,][and references therein]{borko2022,borko2023}. In order to 
make use of the information about the physical parameters of the system 
held by the short-term perturbations, an adequately accurate theoretical 
description is needed. The goal of our study is to contribute to this pool 
of methods that deal with the short-term effects in stellar triples.

This work is a continuation of \citet{bv2015}, which was motivated by the aim to develop a high-order
model of secular dynamics of stellar triples. They used
the Lie-Hori perturbative approach to eliminate terms with orbital
periods of both the inner binary and outer orbits of the Hamiltonian
describing motion of the system. Focusing on the secular problem, they
omitted analysis of the eliminated periodic terms. Yet the latter are
of astronomical relevance, especially when the inner binary is eclipsing.
Current photometric surveys, such as Kepler or TESS, often reveal and
allow us to precisely characterize irregularities in the exact periodicity
of the eclipse sequence. These effects, broadly termed eclipse timing
variations (ETVs), may have a different origin.
{For instance, as the center of mass of the inner binary 
periodically moves along the line of sight to the observer, due to
its revolution about the global center of mass of the
whole system, epochs of eclipses are either delayed or advanced;
this phenomenon is often termed the light-travel-time effect.
Analysis of the light-travel-time effect has a century-long history \citep[e.g.,][]
{wol1922,irw1952}, and the current advancement in the accuracy of
observational data has recently motivated formulation of its more
accurate treatment \citep[e.g.,][]{conroy2018,vok2026}}.
Yet another class of ETVs, whose interest has also been revived by
applications in exoplanet system studies, stems from 
gravitational interactions between the inner binary and the companion
star. In general, if properly modeled, ETVs provide a powerful constraint
on the system. To fully exploit the information contained
in the ETV data, a precise mathematical description is needed at the
level of observation accuracy. Recent discoveries of spectacularly
compact triple systems push the requirements on the ETV description to
a much higher level than needed a decade or two ago.

A masterful treatment of ETVs that today serves as the standard approach 
has been developed by Tamas Borkovits and his collaborators over the past 
two decades \citep[see, e.g.,][for that reason, many of their results helped us check the validity of our work]{borko2003,borko2007,borko2011,borko2015,borko2023}. 
Despite the success of this default approach, we find it beneficial 
to provide an alternative methodology for the ETV computation with the hope 
of achieving a high accuracy in future work and perhaps more clarity for some 
readers. Here we outline the general principles of our approach and apply 
the method to a coplanar configuration of the triple systems and a moderate 
eccentricity of the inner eclipsing binary \citep[We note that a somewhat similar 
analysis to ours has been used in context of the transit timing variations in 
exoplanetary systems by][]{nes2008,nes2009}. The coplanarity is also in 
accordance with our ambition to develop a scheme applicable to compact triple 
systems that were suggested to form by a common disk instability 
\citep[e.g.,][]{toko2021}. Once set up, generalization to the noncoplanar case 
and large eccentricity of the binary is only a matter of algebraic difficulty, 
which may be readily overcome with the aid of computer software. This extension
of our approach is left for future work. 

\section{General setup}\label{genset}
We assumed the obvious 2+1 hierarchy of a stable system of three stars and
adopt the usual terminology of inner orbit, composed of a binary star, and
outer orbit, describing motion of the third star with respect to the barycenter
of the binary. The masses of stars in the inner binary system are $m_0$ 
and $m_1$, and the mass of the third component is $m_2$. The total mass of the 
inner system is
$M_1=m_0+m_1$ and the total mass of the triple system is $M_2=m_0+m_1+m_2$.
We also introduce reduced masses of the inner system $m_1'=m_0m_1/M_1$ and
for the third component motion about the center-of-mass of the binary
system $m_2'=m_2 M_1/M_2$. The notation also benefits from introducing
$X_0=m_0/M_1$ and $X_1=m_1/M_1$, the respective mass contributions of both
components of the binary system to its total mass.

{Neglecting in this work effects due to stellar structure, such as tidal or
rotational distortions (see, though, Appendix~\ref{appb})}, we
idealize stars by point masses and use canonical Jacobi variables to
describe their configuration: (i) $\vv{r}_1$ is the relative position vector
of the components in the binary system (in particular $m_1$ with respect to $m_0$),
and (ii) $\vv{r}_2$ is the relative position vector of
the third star with respect to the center-of-mass of the binary system.
Assuming the whole triple-star system is isolated, the total center-of-mass
performs an ignorable linear motion. The dynamics of $\vv{r}_1$ and $\vv{r}_2$ is
derived from a Hamiltonian, which in the adopted point-mass approximation reads as
\begin{equation}
 {\cal H}\left(\vv{r}_1,\vv{p}_1;\vv{r}_2,\vv{p}_2\right) =
  {\cal H}_1\left(\vv{r}_1,\vv{p}_1\right) +
  {\cal H}_2\left(\vv{r}_2,\vv{p}_2\right) +
  {\cal U}\left(\vv{r}_1,\vv{r}_2 \right) , \label{ham1}
\end{equation}
where $\vv{p}_j=m_j'\,\dot{\vv{r}}_j$ is the momentum associated with $\vv{r}_j$
coordinate (overdot means time derivative; $j=1,2$). The Hamiltonian (\ref{ham1}) is
divided into the two-body Hamiltonians of the respective motion of the binary
system ${\cal H}_1$ and that of the third component ${\cal H}_2$ ($k$ is
Gaussian constant),
\begin{eqnarray}
 {\cal H}_1\left(\vv{r}_1,\vv{p}_1\right) &=& \frac{\vv{p}_1^2}{2 m_1'}-
  k^2\,\frac{m_1' M_1}{r_1} , \label{ham2} \\
 {\cal H}_2\left(\vv{r}_2,\vv{p}_2\right) &=& \frac{\vv{p}_2^2}{2 m_2'}-
  k^2\,\frac{m_2' M_2}{r_2} , \label{ham3}
\end{eqnarray}
and the interaction part,
\begin{equation}
 {\cal U}\left(\vv{r}_1,\vv{r}_2 \right) =
  -k^2\,\frac{m_2 M_1}{r_2} \sum_{n\geq 2}\chi_n\,\left(\frac{r_1}{r_2}\right)^n
  P_n\left(\cos S\right) =  \sum_{n\geq 2}\,{\cal U}_n\label{int},
\end{equation}
with $\cos S = \vv{r}_1\cdot\vv{r}_2/(r_1r_2)$, $P_n$ standing for the Legendre polynomial
of degree $n$, and
\begin{equation}
 \chi_n=X_0X_1\left[X_0^{n-1}-\left(-X_1\right)^{n-1}\right].
\end{equation}
It is worth recalling that $\chi_n=0$ for the odd-degree multipoles and
equal masses binaries (i.e., $m_1=m_0$ case).

\citet{bv2015} used the Lie-Hori transformation method to eliminate terms with
orbital periods of the inner binary $P_1$ and the outer star $P_2$ from the
Hamiltonian (\ref{ham1}). As typical in perturbative techniques, this goal can
be achieved only up to some power of a small parameter $\varepsilon$. Assuming
small orbital eccentricities, previous authors often identified $\varepsilon$
with the ratio of the semimajor axes of the inner and outer orbits
\citep[e.g.,][]{har1969,sod1975}. \citet{bv2015} found more general to
define $\varepsilon$ by the ratio of the Delaunay momenta $L$, namely 
\begin{equation}
 \varepsilon = \frac{L_1}{L_2} = \frac{m_1^\prime}{m_2}\sqrt{\frac{M_2
  \,a_1}{M_1 \,a_2}}, \label{smfac}
\end{equation}
involving not only the semimajor axes $a$, but also the stellar masses. With that
choice, the inner orbit two-body Hamiltonian $\cH_1$ is of zero order in
$\varepsilon$, the outer orbit two-body Hamiltonian $\cH_2$ is of the second
order in $\varepsilon$, and the leading (quadrupole, $n=2$) interaction term
in multipole series of ${\cal U}$ is of the sixth order in $\varepsilon$.
\citet{bv2015} succeeded in pushing the procedure to the ninth order in
$\varepsilon$. The transformation between the initial (osculating) variables
and the mean variables is described using a generating function $\cS$, which
itself is developed in a series of $\varepsilon$, namely
\begin{equation}
 \mathcal{S} = \sum_{k > 0} \mathcal{S}_k, \qquad \mathcal{S}_k = O(\varepsilon^k).
  \label{genf}
\end{equation}
The mathematical form of the transformation is based on the exponentiation of
the Lie derivative,
\begin{equation}\label{D:def}
 D_\mathcal{S} = D^1_\mathcal{S}= \left\{ ~~, \mathcal{S} \right\},
  \qquad D^{k+1}_\mathcal{S} = D_\mathcal{S} D^k_\mathcal{S},
\end{equation}
such that for any function, $F$ one has
\begin{equation}\label{exp:D}
 F(\vv{x}(\vv{x}^\ast)) = \left.\exp{\left(D_\mathcal{S}\right)}\,F(\vv{x})
 \right|_{\vv{x}^\ast} = F^\ast(\vv{x}^\ast),
\end{equation}
and the inverse 
\begin{equation}\label{exp:iD}
 F^\ast(\vv{x}^\ast(\vv{x})) = \left.\exp{\left(D_{-\mathcal{S}}\right)}\,F^\ast(
  \vv{x}^\ast)\right|_\vv{x} = F(\vv{x}).
\end{equation}
Here, $\vv{x}$ and $\vv{x}^\ast$ represent the initial (osculating) and mean
variables, respectively. The Poisson bracket in (\ref{D:def}) is a sum of 
two principal parts,
\begin{eqnarray}
 \left\{ F , G \right\} &=& \left\{ F , G \right\}_1 + \left\{ F , G \right\}_2,
  \label{pbc:1} \\
 \left\{ F , G \right\}_j &=& \frac{\partial F}{\partial \vv{r}_j} \cdot
  \frac{\partial G}{\partial \vv{p}_j} - \frac{\partial F}{\partial \vv{p}_j} \cdot
  \frac{\partial G}{\partial \vv{r}_j}, \label{pbc:2}
\end{eqnarray}
where index $j=1$ is used for the inner orbit and $j=2$ for the outer orbit. 
Due to the invariance of the Poisson brackets, partial derivatives
of the above definition can be taken with respect to any set of canonical 
variables attached to both orbits. 
 
The goal of this work is to describe the periodic, and also long-term,
variations in the sequence of eclipses of the inner binary originating from
the three-body interaction in the system. To that end, we first need to 
characterize the exact epochs of the eclipses. 
{The radiation flux profile during eclipses
may depend on a number of fine phenomena such as non-sphericity of 
the stars, limb darkening, large-scale surface features or
oscillations, light reflection in the system and so on. However, these 
effects may only be included in
a detailed numerical model of the system. Since our goal is to
present semi-analytical theory of ETVs, we retrict ourselves to
the geometric concept of minimum star separation in the sky-plane
projection (as it has been adopted in previous works aiming to
reach analytic results). The epoch of minimum separation appears
to best approximate the minimum radiation flux condition. For
systems with nonzero eccentricity of the inner orbits this epoch 
though differs from both the mid-time of the eclipse (defined by
the ingress and egress instants) and the crossing of the central 
meridian \citep[see, Sect.~2.3 and Fig.~3 in][and references
therein]{czi2020}}.

Two major steps have to be taken in our approach. First, we find the
eclipse condition, i.e. the relation between orbital elements of the
system defining the configuration at the eclipse minima 
(Sect.~\ref{condition1}). Then we link the eclipse condition with the
dynamics of the system to establish eclipse timing and its variations
(Sect.~\ref{condition2}). The second step, however, can be made easier
if we express the eclipse condition in terms of mean elements freed
from short periodic variations. 

\section{Eclipse condition}\label{condition}

\subsection{Eclipse condition in osculating elements} \label{condition1}

Although the secular dynamics of an isolated triple system is independent of the choice 
of reference frame \citep[and may be thus formulated using invariant vector orbital 
parameters, e.g.,][ and Appendix~\ref{sec} below]{bv2015,luo2016,tre2023}, the 
characterization of ETVs is linked to an observer in a specific direction in space.
We adopt a standard frame in which the $xy$ reference plane is tangent to the 
celestial sphere and the $z$ axis is directed to the observer. If an eclipse 
occurs, its minimum is related to the configuration of minimum separation between
the inner binary stars projected on the sky-plane, i.e., the minimum of $\rho_1 = 
\sqrt{x_1^2+y_1^2}$. When differentiating $\rho_1$ with respect to the true anomaly $f_1$, 
we find the basic eclipse condition equation
\begin{equation}\label{Fi}
 \cF_0(\vv{r}_1) = \sin{2(f_1+\omega_1)}  + e_1 \sin{(f_1+2 \omega_1)} + 
   e_1 (3-2 \cI) \sin{f_1} = 0.
\end{equation}
Its solution, if found, will relate $f_1$ with three other osculating elements of 
the inner binary (the argument of pericenter $\omega_1$, eccentricity $e_1$, and
inclination $i_1$) present in
\begin{equation}\label{Idef}
 \cI = \frac{\cos^2 i_1}{\sin^2 i_1}+2.
\end{equation}
We refer to this relation as the eclipse condition. Due to the coplanar geometry
of the triple system adopted in this paper, the inclination $i_1$ remains constant,
playing the role of a passive parameter. Eccentricity $e_1$ and argument of pericenter
$\omega_1$ are dynamical variables, evolving due to mutual gravitational perturbations
in the system.

Although it is possible to reduce (\ref{Fi}) to a quartic algebraic equation admitting
analytic solution \citep[see, e.g., Appendix~A in][]{hap2020}, its exact form would be 
too awkward to serve the ETV analysis. Thus we resorted to perturbation techniques, 
assuming that $e_1$ is sufficiently small to let us approximate the eclipse condition
equation up to $O(e_1^4)$ terms as 
\begin{equation} \label{ecoos}
 \cF_0(\vv{r}_1) \approx \sum_{j=0}^4 e_1^j \,\cF_{0j}(\lambda_1,\omega_1, \cI)  = 0,
\end{equation}
where classical expansions of true anomaly functions in Fourier 
series of the mean anomaly $\ell_1$ \citep{bc1961} were applied to obtain expressions 
in terms of the osculating mean longitude\footnote{Formally, $\lambda_1$ is rather the 
argument of latitude, but in the planar system the line of nodes is fixed, so the mean
longitude can be reckoned from the ascending node as well.} $\lambda_1 = \ell_1 + 
\omega_1$, Of course, the restriction to the fourth order level in $e_1$ is not any
fundamental limit and may easily be relaxed to a higher order at the expense of a slightly 
more involved algebraic manipulation.  

Here, we list the first two functions of (\ref{ecoos}):
\begin{eqnarray}
\cF_{00} & = & \sin{2 \lambda_1},  \label{Fi00} \\
\cF_{01} & = &  (3-2 \cI) \sin{(\lambda_1-\omega_1)} - \sin{(\lambda_1+\omega_1)}
 \nonumber \\
 & & + 2 \sin{(3 \lambda_1 - \omega_1)}. \label{Fi01}  
\end{eqnarray}
The unperturbed (circular) eclipse condition equation $\cF_{00}=0$
admits two roots
\begin{equation} \label{lamcir}
 \lambda_{10} =   \frac{\pi}{2},\mbox{~~and~~}  \lambda_{10} = -  \frac{\pi}{2},
\end{equation}
where the plus sign refers to the primary eclipse, and the  minus sign to 
the secondary eclipse. Of course, any integer multiple of $2 \pi$ can be 
added to these values. On the other hand $\lambda_1=0$, or $\lambda_1=\pi$ 
would satisfy  $\sin{2 \lambda_1}=0$ as well, but they refer to the maximum 
of the projected distance $\rho_1$.

Perturbing (\ref{lamcir}), we assumed the solution form
\begin{equation} \label{ansla1}
 \lambda_1 \approx \lambda_{10} + \sum_{j=1}^4 e_1^j\, \lambda_{1j},
\end{equation}
which is accurate up to $O(e_1^4)$ terms.
Substituting (\ref{ansla1}) into (\ref{ecoos}), expanding in series of eccentricity, and 
equating to zero the coefficients of the subsequent $e_1^j$ terms, we found two solutions for 
the primary and secondary eclipse conditions (with the upper and lower signs, respectively):
\begin{eqnarray}
 \bar{\lambda}_1^\pm &\!\!\! =\!\!\! & \pm \frac{\pi}{2} \mp  k_1\Biggl\{
 \cI \mp \frac{1}{2}\left( 2 \cI^2 - 2 \cI - 1\right)\, h_1 + \nonumber \\
 &\!\!\! \phantom{=}\!\!\!  &  \quad\frac{1}{2} \cI \left( 2 \cI^2 -4 \cI +1\right)\, h_1^2 + \nonumber \\
 &\!\!\! \phantom{=}\!\!\!  &  \quad\frac{1}{6}\left( \cI -1 \right)\left( \cI^2 - 11 \cI  + 16\right)\, k_1^2 \mp \label{oscucon} \\
 &\!\!\! \phantom{=}\!\!\!  & \quad \frac{1}{8}\left[4\cI\left(\cI -1 \right)\left( 2\cI^2 - 4 \cI  + 1\right)-1\right]\, h_1^3 \mp \nonumber \\ 
 &\!\!\! \phantom{=}\!\!\!  &  \quad \frac{1}{8}\left[4\cI\left(\cI -1 \right)\left( 2\cI^2 - 16 \cI  + 31\right)-56\cI+53\right]\, k_1^2 h_1 \Biggr\}\; . \nonumber
\end{eqnarray}
Here, $e_1$ and $\omega_1$ are encapsulated in non-singular elements:
\begin{equation}
 h_1 = e_1 \sin{\omega_1}, \qquad k_1 = e_1 \cos{\omega_1}.
\end{equation}
(The inner binary is often near circular, making $\omega_1$ an ill-defined
parameter, while $h_1$ and $k_1$ suitably remove this problem).
The bar above $\lambda_1^\pm$ has been added only to avoid the clash of symbols in
the next section. Equation~(\ref{oscucon}) has been the basis for the classical apsidal
perturbation of eclipse epochs discussed, for example, in \citet{gg1983}, later 
corrected and extended to the order $e_1^6$ by \citet{gb1995}.

Although the eclipse condition (\ref{oscucon}) involves only the osculating 
elements of the inner binary, it remains influenced by the third component  
through the perturbations in these elements. These perturbations can be partially 
eliminated by using the mean elements. Although this step may appear to insert
complications into the solution, we believe that the use of mean orbital elements in fact
sheds conceptual clarity into the formulation of ETVs.

\subsection{Eclipse condition in mean elements} \label{condition2}

Mean orbital elements differ from osculating elements by the absence of 
short period terms, namely those of the $P_1$ and $P_2$ periods, as well 
as their fractions and combinations. Accordingly, they represent a solution 
of the equations of motion derived from a Hamiltonian in which these 
short period terms have also been eliminated (Sect.~\ref{genset}). 
The construction of the Lie type generating function $\mathcal{S}$ that
allows the transition between osculating and mean variables for 
hierarchic triple stellar systems was described in \cite{bv2015}. 
Limiting formal accuracy to the sixth power of $\varepsilon = 
L_1/L_2$, we can use the algorithm of \cite{bv2015} to transform 
the left-hand side of the eclipse condition equation (\ref{Fi}) into 
a function of mean variables $\vv{x}^\ast$,
\begin{equation} \label{ftrans}
 \cF_0(\vv{x}) = \cF_0(\vv{x}^\ast) + \cF_3(\vv{x}^\ast) + \cF_5(\vv{x}^\ast) +
  \cF_6(\vv{x}^\ast) = \cF(\vv{x}^\ast), 
\end{equation} 
with
\begin{eqnarray}
  \cF_3 &=& \left\{ \cF_0 , \cS_3^2 \right\}_1, \label{order3} \\
  \cF_5 &=& \left\{ \cF_0 , \cS_5^2 \right\}_1, \label{order5} \\
  \cF_6 &=& \left\{ \cF_0 , \cS_6^1 + \cS_6^2 \right\}_1 + \frac{1}{2}
 \left\{\cF_3 , \cS_3^2 \right\}_1, \label{order6}
\end{eqnarray}
where each $\cF_k = O(\varepsilon^k)$. The generators $\cS_k^1$ and
$\cS_k^2$ are of the order $\varepsilon^k$. They differ by the arguments:
$\cS_k^2$ are independent on $\ell_1$, whereas $\cS_k^1$ are functions 
of both mean anomalies $\ell_1$ and $\ell_2$. Their expressions 
are given in Appendix~\ref{apps}. We recall that $\cF_0(\vv{x}^\ast)$ 
above stands for the function from Eq.~(\ref{Fi}), where each osculating
element is directly substituted with the respective mean element  
(e.g., $e_1$ with $e^\ast_1$). 

Once the functions $\cF_k$ are derived, we face the problem of solving the 
equation $\cF(\vv{x}^\ast) = 0$ to obtain the eclipse condition for 
mean elements. From now on, until further notice, all expressions 
will involve only  the mean elements, so the asterisks will be omitted for
the sake of brevity. As in the previous section, the eclipse condition
is a relation between the mean longitude $\lambda_1$ and the 
remaining mean variables.
Thus, in order to derive it by means of the perturbation method, we assumed
\begin{equation}\label{lam1}
 \lambda_1  = \lambda_{10} + \lambda_{13} + \lambda_{15} + \lambda_{16},
\end{equation}
with each $\lambda_{1k} = O(\varepsilon^k)$, and substitute into
(\ref{ftrans}). Separating the terms of the same order in $\varepsilon$,
we found the following chain of equations to be solved for $\lambda_{1k}$:
\begin{eqnarray}
  \cF_0   & =  &  0,  \label{con:0}\\
  \cF_3  +  \cF'_0  \, \lambda_{13} & =  & 0,  \label{con:3}\\
  \cF_5  +  \cF'_0  \, \lambda_{15} & =  & 0, \label{con:5} \\
  \cF_6 + \cF'_3  \, \lambda_{13}
 + \frac{1}{2} \cF''_0  \,  \lambda_{13}^2  +  \cF'_0  \, \lambda_{16}
 & =  & 0, \label{con:6}
\end{eqnarray}
where each $\cF_k$ stands for $\cF_k(\lambda_{10})$ and the prime symbol refers to
differentiation with respect to mean longitude $\lambda_1$. Starting from $\varepsilon^3$
level in (\ref{con:3}), the equations have a common factor $ \cF'_0  \, \lambda_{1k}$
for the unknown $\lambda_{1k}$ and a source represented by the preceding terms on
the left-hand side of each of those equations. Using (\ref{Fi00}) and (\ref{Fi01}) one
can easily show that $\cF'_0 =-2 \,[1\pm (\cI +1)h_1+O(e_1^2)]$, in each of 
the above equations. Although straightforward, solution of $\lambda_{1k}$
represents a spectacular algebraic burden if continued to large orders in
$\varepsilon$. The fine-tuned code written in \texttt{Mathematica} package proved to be
an essential tool in this respect. Observe that the generating function $\mathcal{S}$ 
contains a linear superposition of various multipoles of the interaction potential 
(\ref{int}) at the lowest orders of $\varepsilon$, but nonlinear couplings 
appear starting from the $\varepsilon^6$ level. The same behavior is reflected
in contributions to $\lambda_1$.
At orders $\varepsilon^3$ and $\varepsilon^5$, notably in (\ref{con:3}) and (\ref{con:5}),
only quadrupole and octupole couplings play a role. But starting from the order 
$\varepsilon^6$ in (\ref{con:6}), the solution represents a complicated mixture of
the same-level
generators $\cS$ and also nonlinear effect of the quadrupole interaction between the
inner and outer orbits. At higher order things become even more complex. 

Looking at Eq.~(\ref{con:0}) we recognized the equation of the eclipse condition 
(\ref{Fi}) for the osculating elements. Hence, its solution -- or rather a pair
of solutions -- is already known as
\begin{equation}
 \lambda^\pm_{10} = \bar{\lambda}^\pm_{1},
\end{equation}
where $\bar{\lambda}^\pm_{1}$ is given by Eq.~(\ref{oscucon}), with all symbols
now representing
the mean elements.

The remaining equations require treatment similar to that of Section~\ref{condition1}:
perturbation technique using $e_1$
as a small parameter. However, we can lower the order of the $e_1$ perturbations when 
reaching subsequent powers of $\varepsilon$. Thus, solving (\ref{con:3}) we stopped
at $e_1^3$, obtaining
\begin{equation} \label{lampm13}
 \lambda^\pm_{13} =  A_{\rm Q}\, \Bigl[\cM_2 \pm \lambda_{131} + \lambda_{132}
    \pm \lambda_{133}\Bigr],
\end{equation}
where  each $\lambda_{13k}=O(e_1^k)$.
The leading factor representing the physical interaction of the inner and outer orbits 
reads as
\begin{equation}
 A_{\rm Q} = \frac{n_2}{n_1} \frac{m_2}{M_2\eta_2^3} \, , \label{ampq2}
\end{equation}
where $n_1$ and $n_2$ denote mean motions of the inner and outer orbits,
simply related to the conserved mean semimajor axes $a_1$ and $a_2$ by the
third Kepler law so that $A_{\rm Q} = O (\varepsilon^3)$, and $\eta_2=\sqrt{1-e_2^2}$. 
The components of Eq.~(\ref{lampm13}) are 
\begin{eqnarray}
\cM_2 & = & f_2-\ell_2+e_2\sin f_2, \\
\lambda_{131} & =  &  \frac{3\cI}{4}\left[\cM_2 h_1 -
  \frac{5}{2}\left(\cS_2 h_1+\cC_2 k_1\right)\right], \label{lam11}\\
\lambda_{132} & = &  \frac{9}{4}\,k_1 \left[\cM_2 k_1 + \frac{5}{2}
  \left(\cS_2 k_1-\cC_2 h_1\right)\right]+  \label{lam21}\\
 &  &  \frac{3}{4}\left(\cI-2\right)\left(\cI+1\right)
  \left[\cM_2\left(k_1^2-h_1^2\right) +\frac{5}{2}\cS_2
  \left(k_1^2+h_1^2\right)\right], \nonumber \\
\lambda_{133} & = & - \frac{15}{16} (\cI^3 - 8 \cI^2 + 14 \cI - 8)\, \cC_2 k_1^3+ \nonumber \\
 & &  \quad \frac{3}{8}\cI^2 (\cI - 2) (2 \cM_2 - 5 \cS_2)\, h_1^3 - \nonumber \\
 & &  \quad \left[ \frac{3}{8} (3 \cI^3 + 4 \cI^2 - 24 \cI + 16)\, \cM_2 + \right.
  \nonumber \\
 & & \quad \left.  \frac{15}{16} \cI (\cI-2) (5 \cI-2) \cS_2 \right] h_1 k_1^2 + 
  \nonumber \\
 & & \quad  \frac{15}{8} (\cI-1)(\cI^2 +\cI - 4) \,\cC_2 h_1^2 k_1,
\end{eqnarray}
where $\cC_2$ and $\cS_2$ are defined in (\ref{LPquadruvara}) and (\ref{LPquadruvarb}).
It should be pointed out that $e_1$ and $A_{\rm Q}$ are in essence independent small
parameters. Therefore, our adopted lowering maximum $e_1$-order in terms proportional to
$A_{\rm Q}$ is an operational rule based on numerical tests rather than fundamental
principles.

With the same truncation level in eccentricity, we solved Eq.~(\ref{con:5}), finding
\begin{equation} \label{lampm15}
  \lambda^\pm_{15} = \frac{15}{64} \frac{X_0-X_1}{\eta_2^2} \left(\frac{a_1}{a_2}\right) 
   A_{\rm Q} \,\Bigl[ \pm \lambda_{150} - \lambda_{151}  \pm \lambda_{152} - \lambda_{153}\Bigr].
\end{equation}
The components of this expression are 
\begin{eqnarray}
 \lambda_{150} &\!\!\! =\!\!\! & 4 \cI \cC_3,  \\
 \lambda_{151} &\!\!\! =\!\!\! & 4 \left[ (\cI + 2) (\cI - 3) \cC_3  h_1 + 
  (\cI^2 - \cI + 5) \cS_3 k_1 \right], \\
\lambda_{152} &\!\!\! =\!\!\! & \cI \left[ (4 \cI^2 - 8 \cI + 9) \cC_3 - 35 
  \bar{\cC}_3 \right] h_1^2 + \nonumber   \\
 &\!\!\! \phantom{=}\!\!\! &  2 \left[  \left( 4 \cI^3 - 4 \cI^2 - 13 \cI + 8 \right) 
  \cS_3 + 35 \cI  \bar{\cS}_3 \right] h_1 k_1 + \nonumber \\
 &\!\!\! \phantom{=}\!\!\!  & \left[ \left(    2 \cI^3 - 16 \cI^2 + 31 \cI - 16 \right) 
  \cC_3  +   35 \cI  \bar{\cC}_3   \right]  k_1^2, \\
 \lambda_{153} &\!\!\! =\!\!\! & (\cI - 2) \left[(4 \cI^3 - 4 \cI^2 + 9 \cI + 9) \cC_3 - 
   35 (\cI + 1)\, \bar{\cC}_3 \right] h_1^3 + \nonumber \\
 &\!\!\! \phantom{=}\!\!\!  & \left[  (12 \cI^4 - 20 \cI^3 - 31 \cI^2 + 55 \cI - 1) 
  \,\cS_3 + \right. \nonumber \\
 &\!\!\! \phantom{=}\!\!\!  & \left. \quad  35 (\cI^2 - \cI - 5)\, \bar{\cS}_3 \right]
  h_1^2 k_1 + \nonumber \\
 &\!\!\! \phantom{=}\!\!\!  &  \left[ (12 \cI^4 - 92 \cI^3 + 221 \cI^2 - 209 \cI + 52) \,
  \cC_3 - \right. \nonumber \\
 &\!\!\! \phantom{=}\!\!\!  & \left. \quad 35 (\cI^2 - \cI + 4) \,\bar{\cC}_3 \right] h_1
  k_1^2 + \nonumber \\
 &\!\!\! \phantom{=}\!\!\!  &  \left[ (  4 \cI^4 - 36 \cI^3 + 101 \cI^2 - 97 \cI + 37) \,
  \cS_3 + \right. \nonumber \\
 &\!\!\! \phantom{=}\!\!\!  & \left. \quad (    35 \cI^2 -\cI + 1)\,  \bar{\cS}_3  \right] 
  k_1^3, 
\end{eqnarray}
where $\cC_3$, $\cS_3$, $\bar{\cC}_3$, and $\bar{\cS}_3$ are defined in Eqs.~(\ref{octC})
to (\ref{octSbar}).

Equation~(\ref{con:6}) is solved up to the square of eccentricity, rendering
\begin{eqnarray}
 \lambda^\pm_{16} & =  &  A^2_{\rm Q}\, \Bigl[ \lambda_{1601} \pm  \lambda_{1611}  
    \pm \lambda_{1612} + \lambda_{1613} \pm \lambda_{1614}  \nonumber \\
    & &  \qquad + \lambda_{1621}+\lambda_{1622}+\lambda_{1623} +\lambda_{1624}
   \Bigr],  \label{lampm16}
\end{eqnarray}
where the last digit of the subscript identifies the origin of a term. In this respect,
we note that $\cF_6$ in Eq.~(\ref{con:6}) is a sum of three Poisson brackets leading 
to the following terms in $\lambda^\pm_{16}$: 
$\lambda_{16k1}$ originate from $\{ \cF_0, \cS^1_6 \}_1$, $\lambda_{16k2}$
from $\{ \cF_0, \cS^2_6 \}_1$, and  $\lambda_{16k3}$ from  $\{ \cF_3, \cS^2_3 \}_1$. 
Next, the left-hand side of (\ref{con:6}) contains two nonlinear contributions
from the previously solved $\lambda^\pm_{13}$ as source terms. Their joint
effects in $\lambda^\pm_{16}$ are $\lambda_{16k4}$.

The contribution due to $\cS^1_6$ dominates%
\footnote{In passing we note that the associated $e_1$-independent term $\lambda_{1601}$
 given in (\ref{l610}) represents the principal ETV contribution in a somewhat theoretical
 limit of an equal-mass binary, and the $e_1$ and $e_2$ eccentricities of the inner and 
 outer orbits are nil (see Figs.~16 and 17 in the supplementary material; see
 Data availability section or 
 \url{https://sirrah.troja.mff.cuni.cz/~davok/etvs_supplementary.pdf} or
 \url{https://www.astro.amu.edu.pl/files/SUPPLT/etvs_supplementary.pdf}).}
(\ref{lampm16}) for two reasons:
(i) Unlike other terms, it provides an effect that is independent of the
eccentricity ($e_1$) of the binary, and (ii) it explicitly results in amplification
of the effect near the pericenter of the outer orbit (this is due to the dependence 
of $\cS_6^1$ on $\ell_1$). As for (i), we obtained
\begin{equation} \label{l610}
 \lambda_{1601}= - \sigma_{16} (16 \cI - 21) \sin{2 \phi_2},
\end{equation}
where
\begin{equation}
 \sigma_{16} =  \frac{1}{8}\frac{M_2}{m_2}\left(\frac{a_2\eta^2_2}{r_2}\right)^3   = 
  \frac{M_2}{m_2}\left(\frac{1+e_2 \cos{f_2}}{2}\right)^3,   \label{sig16} 
\end{equation} 
and $\phi_2=\omega_2+f_2$ is the argument of latitude of the outer star
reckoned from the sky plane.
There are also $e_1$-dependent corrections originating from $\cS_6^1$, namely
\begin{eqnarray} \label{l611}
 \lambda_{1611} & = & \sigma_{16} \left\{\left[ 3 \left(\cI - 8\right) - 4
  \left( 11 \cI^2 - 23 \cI + 36\right) \cos{2 \phi_2} \right] k_1 +\right. \nonumber \\
 & & \qquad \left. \left[4  \left(4 \cI^2 - 7 \cI - 28\right) \sin{2 \phi_2}
 \right]h_1  \right\},
\end{eqnarray}
and
\begin{eqnarray} \label{l612}
 \lambda_{1621} & = &\sigma_{16} \biggl\{ \Bigl[ - 2 \left(8 \cI^3 - 22 \cI^2 -
  6 \cI + 21\right) \,  h_1^2 + \nonumber \\
 & & \qquad  \left( 40 \cI^3 - 122 \cI^2 + 226 \cI - 77\right)\, k_1^2
  \Bigr] \sin{2 \phi_2} +   \nonumber \\
 & & \qquad\; 2  \Bigl[ - 3 \cI^2 + 16 \cI -3 +  \\
 & & \qquad\;\;  \left(44 \cI^3- 89 \cI^2- 52 \cI +52\right)
  \cos{2 \phi_2}  \Bigr]\,  h_1 k_1 \biggr\}\nonumber.
\end{eqnarray}
Next, the contribution of $\cS_6^2$ leads to
\begin{eqnarray}
 \lambda_{1612} & = & \frac{45\,\cI}{32} \Bigl[  \left(\cC_{6} - \cC_{60}\right)
 \, h_1- \cS_6 \, k_1  \Bigr],
\end{eqnarray}
where $\cC_{60}$, $\cC_6$, and $\cS_6$ are given by Eqs.~(\ref{c60coe}) 
to (\ref{s6coe}), and
\begin{eqnarray}
 \lambda_{1622} & = &  - \frac{45}{64} \Bigl[ \left(2 \cI^2 - 2 \cI -7\right)
   \left( \cC_6- \cC_{60} \right) h_1^2  +12 \cS_6  h_1 k_1 + \nonumber\\
 & &  \qquad\;\;  \left(2 \cI^2 - 2 \cI + 5 \right) \left(\cC_6 + \cC_{60} \right) k_1^2
  \Bigr].
\end{eqnarray}
Picking the source terms due to the nested Poisson bracket in (\ref{order6}), namely
$\left\{\cF_3 , \cS_3^2 \right\}_1 = \left\{\left\{\cF_0, \cS_3^2 \right\}_1 , 
\cS_3^2 \right\}_1$, we obtained
\begin{eqnarray}
 \lambda_{1613} &\!\!\! =\!\!\! &  -\frac{1}{128} \left\{ \left[ 225 ( \cC_2^2 +
   \cS_2^2) \cI   + 4 (15 \cI - 152 ) \cM_2^2 \right] k_1 +\right. \nonumber \\
   &\!\!\! \phantom{=}\!\!\!  & \qquad\quad \left.  
   240 (\cI + 1) \cM_2 (\cC_2 h_1 - \cS_2 k_1) \right\}, \\
 \lambda_{1623} &\!\!\! =\!\!\! & \frac{15}{128} \biggl\{
   \left[  2 \left(8 \cI^2 - 28 \cI -3 \right) \cM_2 + 15 \left(4 \cI+1\right)
  \cS_2 \right] \cC_2 h_1^2 +\nonumber \\
  &\!\!\! \phantom{=}\!\!\! & \quad\; \frac{2}{3} \left[ 45 \cC_2^2 \cI (\cI+1) 
    + 4 (3 \cI^2-41\cI+81) \cM_2^2+ \right.  \\
  &\!\!\! \phantom{=}\!\!\! & \quad\; \left. 24 \left(6 \cI-13\right) \cM_2 \cS_2 + 
   45 \left(\cI^2-3\cI-1\right) \cS_2^2 \right] h_1 k_1 + \nonumber \\
  &\!\!\! \phantom{=}\!\!\! & \quad\; \left[  2 (8 \cI^2 +20 \cI -107 ) \cM_2 - 
   15 \left(4 \cI+1\right) \cS_2 \right] \cC_2 k_1^2 \biggr\}.  \nonumber
\end{eqnarray}
Finally, the contribution to $\lambda^\pm_{16}$ originating from the two terms 
of (\ref{con:6}) involving $\lambda_{13}$ (i.e., $\cF_3' \lambda_{13}+\frac{1}{2}
 \cF''_0\,\lambda_{13}^2$) reads as
\begin{eqnarray}
 \lambda_{1614} &\!\!\! =\!\!\! & \frac{\cM_2}{8} \Bigl[
   15 \left(\cI+1\right) \left(\cC_2 h_1 - \cS_2 k_1\right)  +
   \left( 6 \cI -38 \right) \cM_2  k_1 \Bigr], \\
 \lambda_{1624} &\!\!\! =\!\!\! & - \frac{1}{64} \biggl\{
   15 \cC_2 \cI \left[2 (\cI-11) \cM_2 + 15 \left(\cI+1\right) \cS_2\right]
 h_1^2 + \\
  &\!\!\! \phantom{=}\!\!\! & \; 15 \cC_2 \left[2 \left(\cI^2+13\cI-52\right)
 \cM_2 - 15 \cI (\cI+1) \cS_2\right] k_1^2 + \nonumber \\
  &\!\!\! \phantom{=}\!\!\! & \; \left[ 225\, \cC_2^2 \cI \left(\cI+1\right) +
   4 \left(33\cI^2-223\cI+396\right) \cM_2^2 + \right. \nonumber \\
  &\!\!\! \phantom{=}\!\!\! & \; \left. 120 \left(6 \cI-13\right)\cM_2
   \cS_2 - 225 \cI \left(\cI+1\right) \cS_2^2 \right] h_1 k_1
     \biggr\}.\nonumber
\end{eqnarray}

At the end of the laborious step outlined in this Section, we obtained the solution of
the mean longitude in orbit $\lambda_1^\pm$ at the primary and secondary eclipses in a form 
that may be concisely expressed as
\begin{equation}
 \lambda^\pm_1=\sum_{i,j\geq 0} e_1^i A_{\rm Q}^j\, \Lambda_{ij}^\pm\, , \label{ans3}
\end{equation}
with certain upper limits adopted for the indexes $i$ and $j$, and the functions
$\Lambda^\pm_{ij}$ whose time dependence is slow. In particular, the terms of the 
shortest-period follow from the dependence on $\ell_2$ (or $f_2$). 

\subsection{Eclipse timing} \label{eclipsetiming}

\subsubsection{Implicit form of the ETVs}  

Recalling that (\ref{ans3}) is simply
the appropriately rewritten fundamental eclipse constraint (\ref{Fi}), we now 
focus on expressing the epoch of the eclipses in time $t$ rather than the longitude
in orbit $\lambda_1$. The principal advantage of (\ref{ans3}) is that (i)
$\Lambda^\pm_{ij}$ on the right-hand side evolve slowly, and (ii) the mean longitude
$\lambda_1$ on the left-hand side may be expressed as $\lambda_1={\bar n}_1t+
\delta\Lambda$, where ${\bar n}_1$ is the frequency related to the mean
sidereal period on motion%
\footnote{The mean motion $\bar{n}_1$ here expresses the constant part of
 $d\lambda_1/dt$, which is not equal to the $n_1$ symbol used in the
 definition of $A_{\rm Q}$. The former includes perturbation from coupling
 between the two orbits, while the latter is simply related to the mean
 semimajor axis $a_1$ by the third Kepler law. Therefore $\bar{n}_1-
 n_1\propto A_{\rm Q}$.}
and $\delta\Lambda$ is the nonlinear part of time-dependence of $\lambda_1$. 
Both ${\bar n}_1$ and $\delta\Lambda$ may be obtained
by numerical integration of the secular system of equations in 
Appendix~\ref{sec} (Eq.~\ref{secl1}
in particular), or estimated analytically. Importantly, $\delta\Lambda$ 
is again a slow function
of time, changing on the apsidal timescale. As a result, Eq.~(\ref{ans3}) reads as
\begin{equation}
 {\bar n}_1 t^\pm = -\delta\Lambda+\lambda_1^\pm \, , \label{ans4}
\end{equation}
with the index $\pm$ reminding us of different epochs for primary and secondary
eclipses. In reality, we should consider the series of eclipses $\{t_k^\pm\}$ indexed
with an integer number $k$ and observe that both sides of Eq.~(\ref{ans4}) are
angles defined modulo $2\pi$ and its multiples. We fold this indefiniteness into
$\Lambda_{00}^\pm=\pm \frac{\pi}{2}+2\pi k$ and introduce 
\begin{itemize}
 \item the series of uniform-in-time eclipse template $\{{\bar t}_k^\pm\}$ using
       $\bar{n}_1\, {\bar t}_k^\pm = \pm \frac{\pi}{2}+2\pi k$, and \vspace*{1mm}
 \item ETVs as $\delta t_k^\pm=t_k^\pm - \bar{t}_k^\pm$.
\end{itemize}
In summary, we have 
\begin{equation}
 {\bar n}_1\, \delta t_k^\pm = -\delta\Lambda+\Lambda_{\rm etv}^\pm \, , \label{ans5}
\end{equation}
where $\Lambda_{\rm etv}^\pm=\lambda_1^\pm-\Lambda_{00}^\pm=\sum^\prime_{i,j\geq 0} 
e_1^i A_{\rm Q}^j\, \Lambda_{ij}^\pm$ and the symbol $\prime$ of the summation means
that the combination $i=j=0$ is excluded.

\subsubsection{Explicit form of the ETVs}

Equation~({\ref{ans5}) appears to provide the required analytical form of ETVs. However, 
a final step in the algorithm may still be needed. This is because the right-hand side
of (\ref{ans5}) is time-dependent and has to be evaluated at the true epochs
$t_k^\pm$ of eclipses rather than the known template values ${\bar t}_k^\pm$.
Depending on the choice one wants to
adopt, (i) either no further correction is needed if the nonuniform $t_k^\pm$ 
is to be used, or
(ii) corrective terms are to be added if we would use the uniform ${\bar t}_k^\pm$ in the
right-hand side of (\ref{ans5}). Since
$\delta t_k^\pm$ are small compared to the shortest period of $\Lambda_{\rm 
etv}^\pm$, namely $P_2$, we can simply retain the linear terms of the Taylor
series representation of $\Lambda_{\rm etv}^\pm$ about ${\bar t}_k^\pm$.
As a result, we obtained an explicit form of the ETVs,
\begin{eqnarray}
 {\bar n}_1\, \delta t_k^\pm &=& \left[-\delta\Lambda+\Lambda_{\rm etv}^\pm\right]
 \left[1-\frac{1}{{\bar n}_1}\frac{d \Lambda_{\rm etv}^\pm}{d t} \right]^{-1} \label{ans6} \\
  & = & -\delta\Lambda+\Lambda_{\rm etv}^\pm +  \bigl[\bar{n}_1\, \delta t_k^\pm \big]
  \, ,  \nonumber  
\end{eqnarray}
where now all terms depending on the phase of motion of the outer orbit on the right-hand side are evaluated at ${\bar t}_k^\pm$. Since the correction is small, we
express it using
an additive term $[\bar{n}_1\, \delta t_k^\pm]$.

The sufficient accuracy, according to that of $\Lambda^\pm_{\rm etv}$, is
\begin{equation}
 \frac{d \Lambda_{\rm etv}^\pm}{d t} = {\bar n}_2\frac{\partial
  \Lambda_{\rm etv}^\pm}{\partial \ell_2} + \frac{dk_1}{dt} \frac{\partial
  \Lambda_{\rm etv}^\pm}{\partial k_1}, \label{lamder}
\end{equation}
where the first term arises from dependence on the mean anomaly of the
outer orbit $\ell_2$ and the second on the non-singular variable $k_1=e_1\cos\omega_1$
of the inner orbit. Their time derivatives are ${\bar n}_2=d\ell_2/dt$, not exactly 
equal to $n_2$ in the definition of $A_{\rm Q}$, but their difference is small
(at least of the $A_{\rm Q}$ order), and $d k_1/dt=-\frac{3}{4}\,n_2 A_{\rm Q}h_1$ as
shown in Eqs.~(\ref{secz1}). Consequently, the correction term on the right-hand side
of Eq.~(\ref{ans6}) has two contributions:
\begin{equation}
 \bigl[\bar{n}_1\, \delta t_k^\pm \big] = \bigl[\bar{n}_1\, \delta t_k^\pm \big]_1 +
   \bigl[\bar{n}_1\, \delta t_k^\pm \big]_2. \label{corrt}
\end{equation}
The first is associated with the dependence of $\Lambda_{\rm etv}^\pm$ on $\ell_2$ and the
second is associated with its dependence on $k_1$. With the help of Eqs.~(\ref{cs2der})
we obtained
\begin{eqnarray} \label{p2corr}
 \bigl[\bar{n}_1\, \delta t_k^\pm \big]_1 & \!\!=\!\!\! & \mp 8\cI A^2_{\rm Q}\sigma_{16}\,k_1 
  \Biggl\{\left(1\pm\frac{3\cI}{4} h_1\right)\left[1-\left(\frac{r_2}{a_2\eta_2^2}\right)^3
  \right]\mp \\
  & & \hspace*{20mm} \frac{15\cI}{4}\Bigl(h_1\cos 2\phi_2-k_1\sin 2\phi_2\Bigr)\Biggr\} . 
   \nonumber
\end{eqnarray}
and similarly
\begin{equation}
 \bigl[\bar{n}_1\, \delta t_k^\pm \bigl]_2 = -\frac{3\cI^2}{4}
  \frac{\eta_2^3M_2}{m_2}A^2_{\rm Q}\,k_1 h_1 . \label{apsicorr}
\end{equation}
Therefore, both are of the order $A_{\rm Q}^2$ only and in many situations negligible.
\smallskip

\noindent{\it A note on $\delta \Lambda$ term. }It is worth noting that our expression
of the ETVs contains also the nonlinear part $\delta\Lambda$ of the mean longitude $\lambda_1$.
This term follows from the solution of Eq.~(\ref{secl1}), or its generalizations. In
Appendix~\ref{sec} we estimate that its amplitude is $\sim A_{\rm Q} e_1^2\sim (n_2/n_1)\, 
e_1^2$ for equal-mass binaries ($m_0=m_1$), therefore not too significant (see also 
Sect.~\ref{exam}, Fig.~\ref{flam} in particular). However, in the case of binaries with 
large-enough difference in the masses of its components, the octupole coupling between the 
inner and outer orbits enhances the magnitude of $\delta\Lambda$ to $\sim (n_2/n_1)^{2/3} 
e_1e_2$. The effect remains secular in nature with the principal frequency associated
with the difference $\omega_2-\omega_1$ of the periapses (a special situation, not
analyzed here, however occurs in the case of apsidal alignment when the difference
$\omega_2-\omega_1$ is stationary or oscillates about $90^\circ$). Even more complex,
but also
interesting, situation occurs when the inner and outer orbits happen to be in a mean-motion
resonance configuration. The secular model outlined in the Appendix~\ref{sec} then needs
to be extended by the appropriate formulation of the resonant phenomena which may
contribute by additional terms in $\delta\Lambda$. In Sect.~\ref{resonant} we tackle
the problem numerically and demonstrate that in the resonant situation the ETV
series may actually be dominated by contribution of the $\delta\Lambda$ term
\citep[see also][for context]{rap2026}.

Yet another aspect of the $\delta\Lambda$ contribution to the ETV series is as follows.
The regular contribution in $\Lambda^\pm_{\rm etv}$ developed in Sects.~\ref{condition1} and
\ref{condition2} has appropriately a super-index $\pm$ reminding us of a different
functional form for the primary and secondary eclipses. The different sign in the
principal terms implies that primary and secondary ETVs are anti-correlated. Importantly,
the functional form of $\delta\Lambda$ is the same for the primary and secondary
eclipses. As a result, it contributes to the ETV series in a correlated way. In special
situations, when $\delta\Lambda$ would dominate over $\Lambda^\pm_{\rm etv}$, the usual
anti-correlated character of ETVs of the primary and secondary eclipses may therefore
reverse (Sect.~\ref{resonant}).
\begin{figure*}[th]
 \begin{center}
  \includegraphics[width=0.95\textwidth]{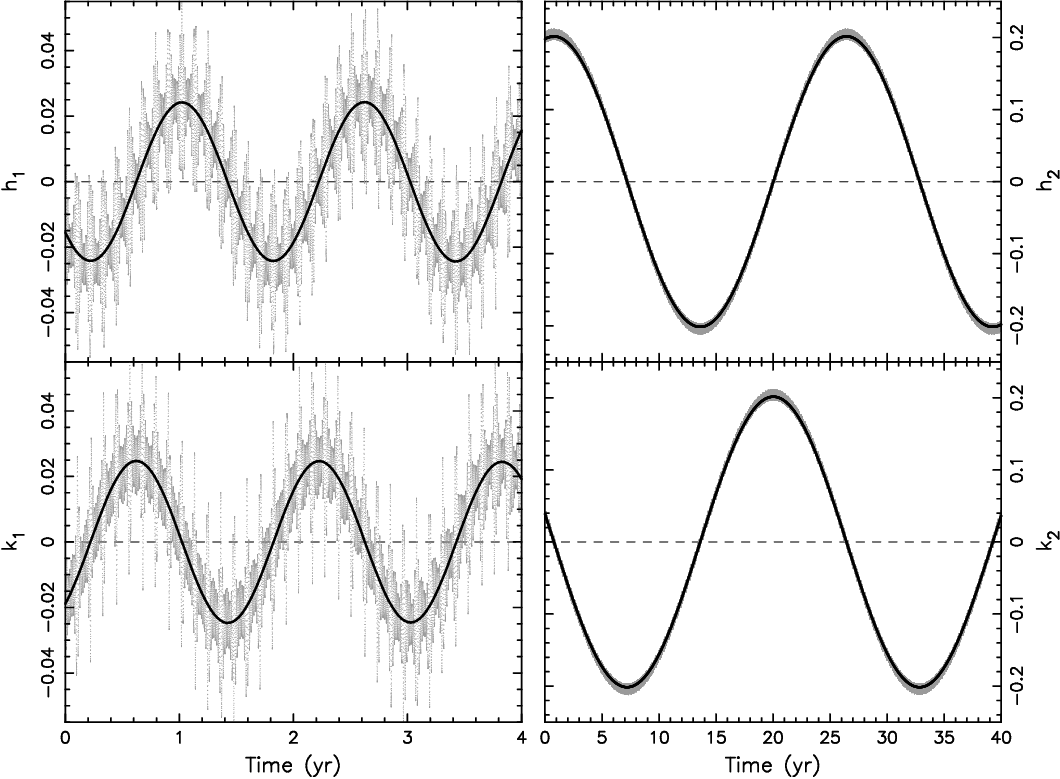}     
 \end{center}
 \caption{Comparison of the osculating (gray dots) and mean (black line) values
 of the non-singular eccentricity elements $(k,h)$ for the inner (left panels) and
 outer (right panels) orbits. We assumed an equal-mass binary with $m_0=m_1=
 2$~M$_\odot$ and a third star with $m_2=4$~M$_\odot$. Initial osculating values of
 the inner and outer periods were $P_1=4$~days and $P_2=42$~days, inner and outer
 eccentricities were $e_1=0.03$ and $e_2=0.2$, and inclination values were $i_1=i_2=80^\circ$. For
 definiteness, we also set initial osculating values of the argument of pericenter of
 $\omega_1=0^\circ$ and $\omega_2=45^\circ$ and osculating mean anomalies of
 $\ell_1=0^\circ$ and $\ell_2=90^\circ$. The mean elements were determined by an
 online digital filtering procedure described in the text. Time at the abscissa
 has been shifted by $2.5$~yr since the initial epoch of the simulation. This is
 because the architecture of the digital filter provides the first mean elements
 value at $2.4334$~yr after the origin. The strong perturbation in a compact triple
 system makes the amplitude of the short period terms of $(k_1,h_1)$ comparable to
 the amplitude of the mean element variation (the largest amplitude epochs coincide
 with periastron passage of the third star in the system).}
 \label{f0}
\end{figure*}
\begin{figure*}[th!]
 \begin{center}
  \includegraphics[width=0.95\textwidth]{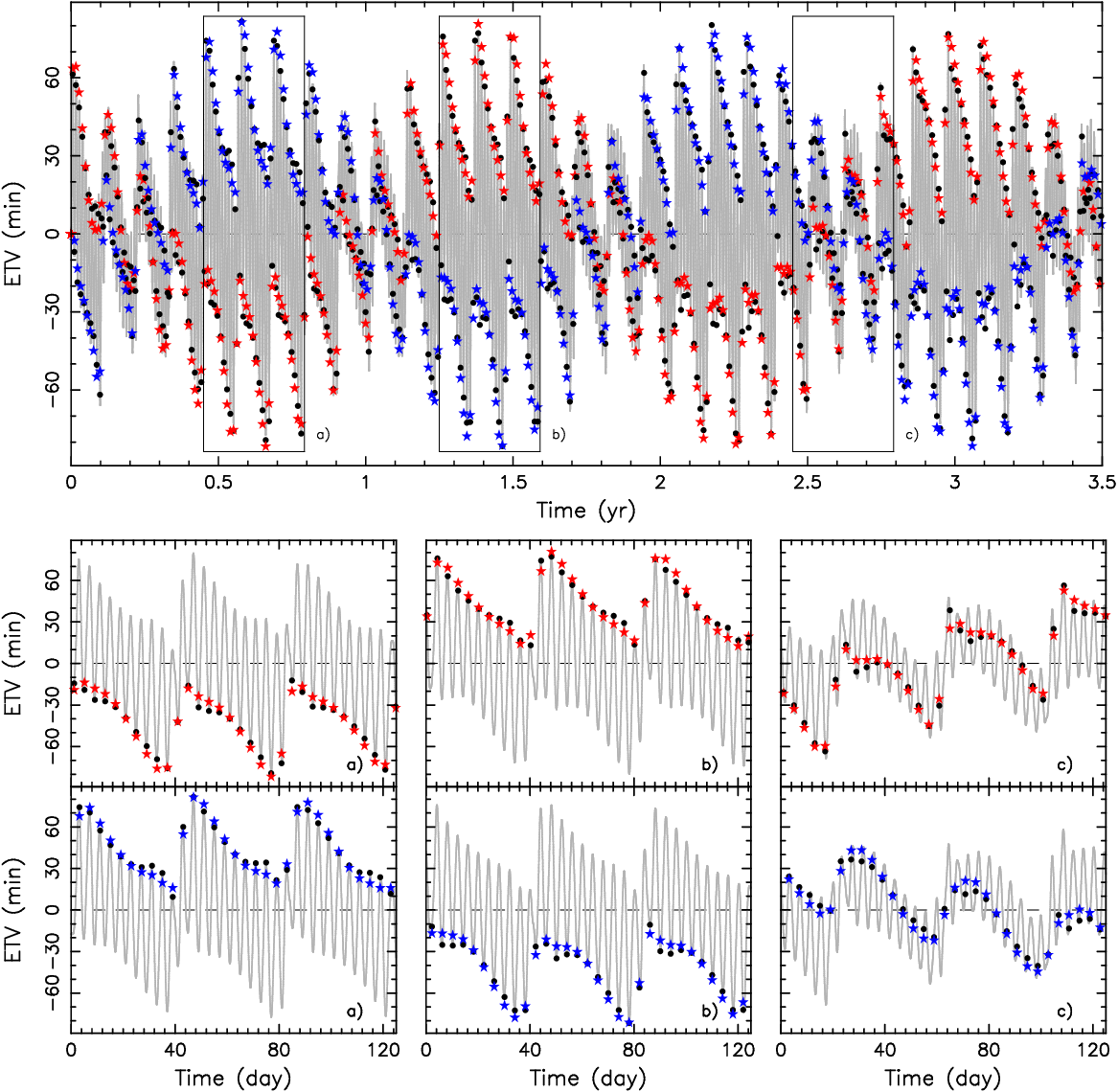}
 \end{center}
 \caption{ETV series for a coplanar triple system with masses $m_0=m_1=2$~M$_\odot$ and 
 $m_2=4$~M$_\odot$, inner and outer periods of $P_1=4$~days and $P_2=42$~days, inner and outer
 eccentricities of $e_1=0.03$ and $e_2=0.2$, and inclination values of $i_1=i_2=80^\circ$ (case~1 
 simulation). The gray line is the periodic part of the eclipse
 condition $\cF_0$ from (\ref{Fi}), and black circles are epochs of the primary and 
 secondary eclipses; both were determined numerically. The red and blue stars are ETVs of 
 primary and secondary eclipses provided by Eq.~(\ref{ans6}), with $\Lambda^\pm_{\rm etv}$
 given in Sect.~\ref{condition2} ($\delta\Lambda$ set to zero, see Fig.~\ref{flam}). 
 The upper panel shows a continuous signal over $3.5$~yr, and the bottom panels zoom into 
 $125$-day windows shown by rectangles in the upper panel. The shortest period of the gray 
 line is $P_1$ of the binary. The ETVs have a $P_2$ periodicity and an about $30$~min amplitude 
 due to the terms originating from the quadrupole coupling (\ref{lampm13}), but the
 higher-order quadrupole terms still contribute with an about $8$~min amplitude. The secular
 effect with an approximately $1.6$~yr period is due the apsidal precession of the inner 
 binary (the period of apsidal precession of the outer orbit is about $25.64$~yr). In spite
 of the small $e_1$ value, this effect has the largest amplitude because of its long-term 
 accumulation \citep[e.g.,][]{gg1983,gb1995}. The residual mismatch between the synthetic
 eclipses and theory is likely due to still higher-order couplings between the inner and 
 outer orbits.}
 \label{f1}
\end{figure*}

\subsection{A brief comparison with previous ETV formulations}\label{compa}
Here we restrict our analysis to ETVs originating from the physical interaction of the
inner and outer orbits of the triple system. In passing, we note that the secular 
contribution due to the apsidal precession of the binary given in (\ref{oscucon}) and
reflected in $\lambda^\pm_{10}$ has previously been given in its correct
form by \citet{gb1995}. To the order $e_1^4$, our result agrees with their result.

Skipping the early studies of the three-body motion in relation to observational
consequences for stellar triples \citep[e.g.,][]{brown1936b,har1969,sod1975}, we
mainly compare our results with the theory developed by Borkovits and colleagues
in a series of papers over the past two decades 
\citep[see][]{borko2003,borko2007,borko2011,borko2015}. The last of these references 
is our primary source of comparison, which provides a formulation of ETVs for a
general case of noncoplanar inner and outer orbits. Here we
reduce these results to the coplanar case, adequate to the limitation of our analysis.
On the other hand, while our formulation accounts for the inclination $i_1$ of the
eclipsing binary, the formulas in \citet{borko2015} assume $i_1=90^\circ$. To make
a direct comparison, we thus set $\cI=2$ in our results.

Comparing the long-period ($P_2$-timescale) quadrupole contribution given in Eq.~(5) of
\citet{borko2015} with our formulation of $\lambda^\pm_{13}$ in Eq.~(\ref{lampm13}) above,
we note two differences: (i) while the $e_1$-independent part is in agreement, the
part linear in $e_1$ has an opposite sign when compared to our $\lambda_{131}$ entry in
Eq.~(\ref{lampm13}), and (ii) numerical coefficients of the 
higher-order $e_1$ terms do not agree. Similarly, the long-period octupole contribution
given in Eq.~(14) of \citet{borko2015} is to be compared to our $\lambda^\pm_{15}$ in
Eq.~(\ref{lampm15}). Here we observe that (i) the leading $e_1$ independent contributions
in both formulations have the opposite sign, and (ii) the higher order $e_1$-dependent
terms are different. Finally, comparing the contribution termed "$P_2$ timescale 
residuals of the $P_1$ timescale dynamical effects" by \citet{borko2015} with our 
$\lambda^\pm_{16k1}$
($k=0,1$) terms in Eqs.~(\ref{l610}) and (\ref{l611}), we note that the first,
$e_1$-independent part fully agrees, while the $e_1$-dependent correction does not.

The apparent sign mismatch of the quadrupole and octupole terms mentioned above is
readily explained by an opposite orientation of the $z$-axis of the reference system
used in both studies. In Borkovits et~al. analyses, the observer is oriented
along the negative direction \citep[see the first paragraph in Sect.~2.1 of][]{borko2011}, 
while here we assume observer along the positive direction of
the $z$ axis. Consequently, the meaning of primary and secondary eclipses is interchanged
with respect to the $\lambda_{10}$ values in (\ref{lamcir}). As a result, the
quadrupole-related terms agree up to $e_1$ order, and the octupole-related terms agree
up to $e_1$-independent level. At higher orders in $e_1$ we did not reach the match. 
Although we do not have an explanation for this difference, {some of these details
may arise from slightly different definition of the orbital elements used in both
approaches.} However, we also note terms $\propto e_1 \sin 3\omega_1$ or
$\propto e_1 \cos 3\omega_1$ in Eq.~(14), and similarly $\propto e_1^2 \sin 4\omega_1$
or $\propto e_1^2 \cos 4\omega_1$ in Eq.~(A14), of \citet{borko2015} that apparently
violate the expected d'Alembert rules. This may indicate misprints on that side.

Apart from $\lambda_{16k1}$ terms, all other $\varepsilon^6$ contributions in
(\ref{lampm16}) are new in our opinion. The role of the nonlinear secular part in
$\lambda_1$, namely $-\delta\Lambda$ in Eqs.~(\ref{ans5}) and (\ref{ans6}), is also
a novel feature of our analysis. Although oftentimes very small, there are specific 
configurations of compact triples in which it may take the leading role 
(Sect.~\ref{resonant}).
\begin{figure}[th]
 \begin{center}
  \includegraphics[width=0.48\textwidth]{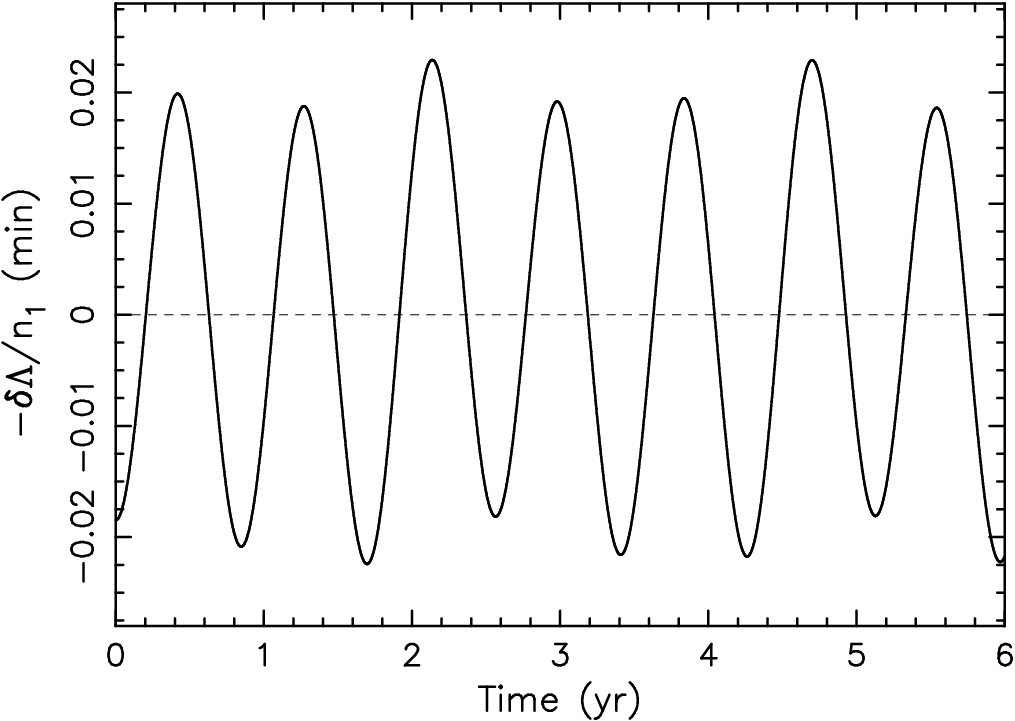}
 \end{center}
 \caption{Numerically reconstructed nonlinear part of the mean longitude
  in orbit $\lambda_1$ scaled by the mean motion $\bar{n}_1$, namely $-\delta
  \Lambda/\bar{n}_1$ in minutes, for the case~1 triple
  system. Time at the abscissa has been shifted as in Fig.~\ref{f1}. As expected,
  the potential contribution to the ETVs is small in this case.}
 \label{flam}
\end{figure}
\begin{figure*}[th]
 \begin{center}
  \includegraphics[width=0.95\textwidth]{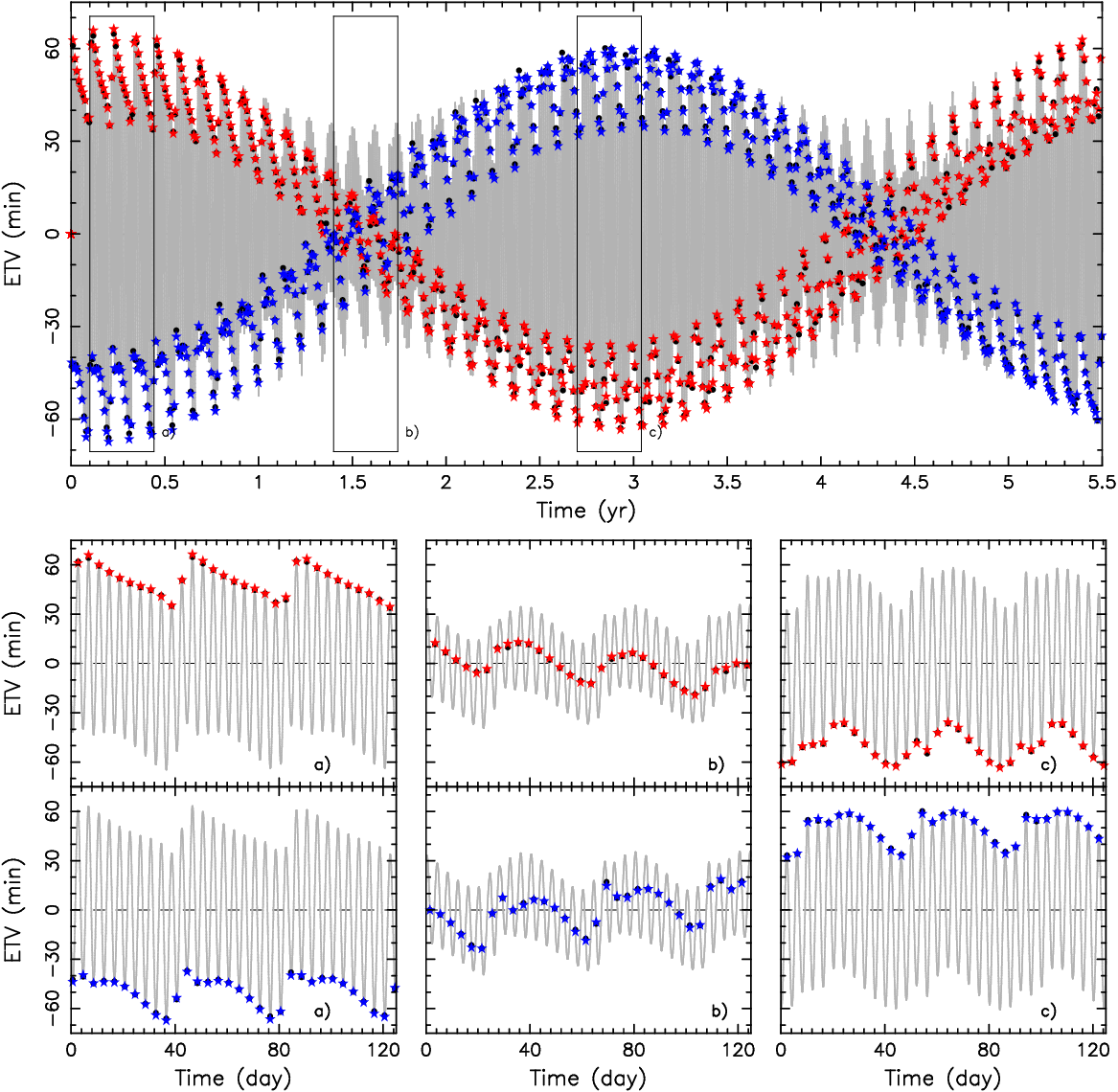}
 \end{center}
 \caption{Same as in Fig.~\ref{f1} but for a slightly different mass hierarchy in the
  system: $m_0=3.2$~M$_\odot$, $m_1=3.2$~M$_\odot$, and $m_2=1.6$~M$_\odot$; inner and outer periods of
  $P_1=4$~days and $P_2=42$~days; inner and outer eccentricities of $e_1=0.03$ and $e_2=0.2$, and 
  inclination values of $i_1=i_2=80^\circ$ (case~2 simulation; all being initial osculating values).
  The smaller mass of the outer star implies a longer 
  apsidal precession period of the binary ($\simeq 5.55$~yr) but a shorter apsidal precession of the
  outer orbit ($\simeq 15.95$~yr). In spite of a larger $\varepsilon$ parameter in this case, the 
  amplitude of the ETVs is smaller than in case~1. This is because the hierarchy of the 
  $\varepsilon'$ parameters is opposite (see the text).}
 \label{f2}
\end{figure*}
\begin{figure*}[th]
 \begin{center}
  \includegraphics[width=0.87\textwidth]{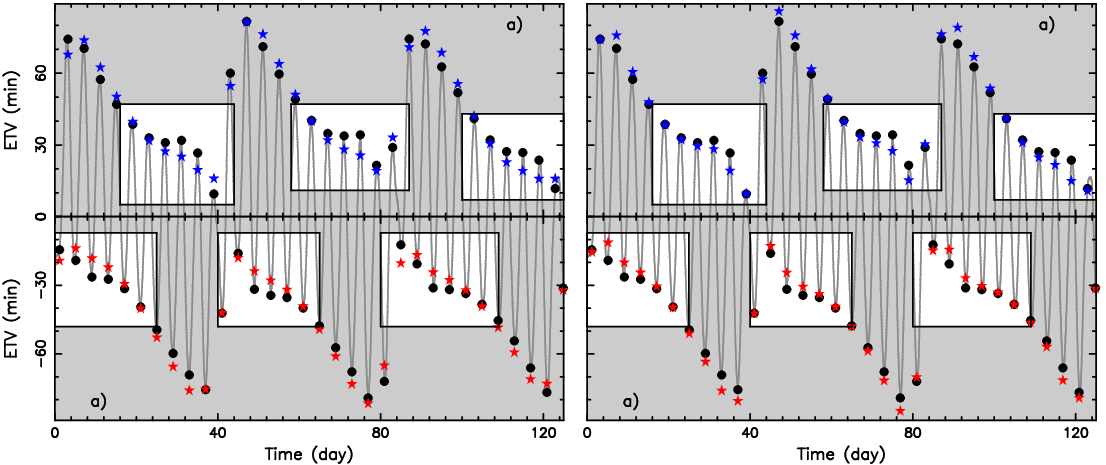}     
 \end{center}
 \caption{Results of a simple test aimed at understanding the persisting mismatch of the synthetic 
 ETVs (black circles) and our analytical formulation (red stars). Data for the case~1 orbit were used, 
 in particular segment (a) shown at the bottom and left panel in Fig.~\ref{f1}. These results
 are reproduced in the left panels here (upper panels for the primary eclipses, lower panels for the 
 secondary eclipses). The right panels show results in which the ETV contribution from the $\cS_6^1$ 
 generator (Eqs.~\ref{l610} to \ref{l612}) has been multiplied with a fudge factor of $\varsigma=1.55$. 
 Data in the white squares highlight epochs near periastron passages of the outer orbit.}
 \label{f1fudge}
\end{figure*}
\begin{figure*}[th]
 \begin{center}
  \includegraphics[width=0.95\textwidth]{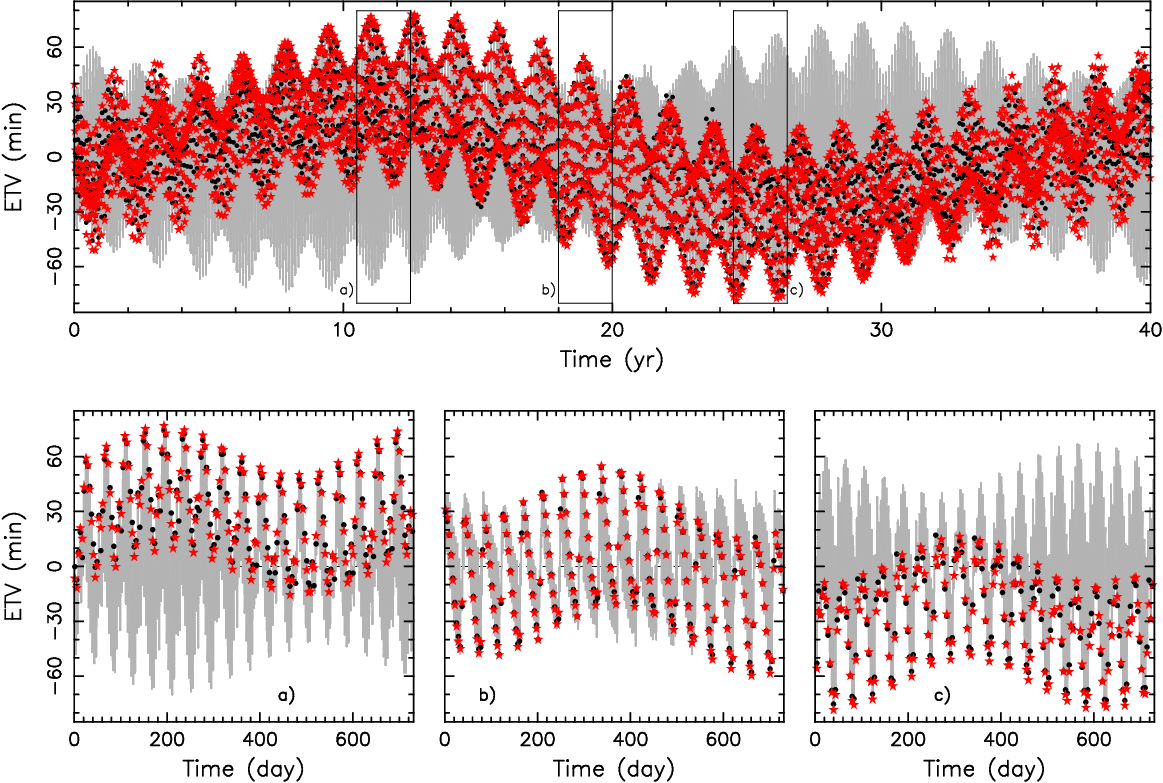}
 \end{center}
 \caption{ETV series for a coplanar triple system with masses $m_0=3$~M$_\odot$, $m_1=1$~M$_\odot$
 and $m_2=4$~M$_\odot$; inner and outer periods of $P_1=4$~days and $P_2=42$~days; inner and outer 
 eccentricities of $e_1=0.03$ and $e_2=0.2$; and inclination values of $i_1=i_2=80^\circ$ (the small parameter
 in (\ref{smfac}) has a value of $\varepsilon\simeq 0.108$ in this case). The gray line is the periodic 
 part of the eclipse condition $\cF_0$ from (\ref{Fi}), and black circles are epochs of the primary 
 eclipses, both determined numerically. The red stars are ETVs from Eq.~(\ref{ans6}), with 
 $\Lambda^\pm_{\rm etv}$ given in Sect.~\ref{condition2} ($\delta\Lambda$ set to zero;
 here we show just the primary eclipses for clarity of the figure; the comparison for the
 secondary eclipses is in the supplementary material mentioned in the data availability section). 
 The upper panel shows a continuous signal over $40$~yr, and the bottom 
 panels zoom into $2$-yr windows shown by rectangles in the upper panel. The $P_2$-periodic terms are 
 dominated by the quadrupole coupling (\ref{lampm13}), with an amplitude of about $30$~min, but the 
 octupole and higher-order quadrupole terms, given in (\ref{lampm15}) and 
 (\ref{lampm16}), both contribute significantly with about $9$ and $8$~min amplitudes. The secular 
 effects are composed of the $1.6$~yr (proper frequency) and $34.2$~yr (forced frequency) period 
 contributions to the apsidal precession of the outer orbit (Appendix~\ref{sec}), with about $16$ 
 and $30$~min amplitudes.}
 \label{f3}
\end{figure*}

\section{Examples}\label{exam}
In this section, we compare our results with numerically modeled synthetic
triple systems. In the first step, we use numerical simulations of planar 
triples with controlled parameters (masses and orbital elements) and generate
a synthetic set $t_k$ ($k=1,\ldots, N$) of both primary and secondary eclipses
which conform with our definition in Sect.~\ref{condition1} (epochs of 
minimum distance of the binary components projected onto the sky-plane). We
numerically fit their sequence using a linear function of time, representing
them with a uniform sequence $t'_k=kP+c$ with adjusted $P$ and $c$ and a 
corresponding frequency $\bar{n}_1=2\pi/P$ ($P$ should realize the sidereal
mean period, and $\bar{n}_1$ the frequency introduced in Eqs.~(\ref{ans4})
to (\ref{ans6})). The differences $\Delta_k=t_k-t'_k$ are the synthetic ETVs.
On the theoretical side, $\Delta_k$ should correspond directly to their
analytic formulation summarized in Sec.~\ref{condition2}.

The numerical model uses Jacobi variables introduced in Sect.~\ref{genset} and a short 
timestep of $5\times 10^{-5}$~day. In passing, we note that the equations of motion we used 
do not rely on the multipole split of the inner and outer orbits in the triple system 
\citep[see, e.g., Eqs.~(1) in][]{sod1984}, effectively representing perturbations of all
multipoles. For comparison, we also programmed partial representations with multipole 
series (\ref{int}) truncated to an arbitrary degree $n$. Apart from incomplete 
representation of secular frequencies when low $n$ values were used (say $n\leq 4$), we did 
not observe significant differences in the intended tests of our analytical formulation of 
ETVs. In the output, the Cartesian $(\vv{r}_1,\vv{p}_1,\vv{r}_2,\vv{p}_2)$ have been 
transformed into osculating orbital elements. In order to proceed in a fully controlled 
way, we do not use the procedure of Appendix~\ref{sec} to determine the mean orbital 
elements of both orbits that are necessary for our analytical formulation of ETVs. Rather, 
we implemented an on-line digital filter in our propagation code and evaluated them 
numerically. We use well tested digital filters based on the Kaiser window and described in
Sect.~3.4 of \citet{quinn1991}, in particular their sequence of AAAB filters. At the input 
of the first filter we sample the osculating orbital elements with a timestep of $0.01$~day 
and retain only every 10th output for the filter of the next level. With that procedure, 
the resulting elements computed by the top B filter effectively suppress all signals with 
periods less than $67$~days (decimation factor $<10^{-4}$), and let pass the signal with 
periods larger than $200$~days (the effective distortion of the slow band is $<10^{-4}$ for 
these long periods). As an example, we show in Fig.~\ref{f0} results for non-singular 
eccentricity elements $(k_1,h_1)$ and $(k_2,h_2)$ of the inner and outer orbits for our 
first equal-mass system in Sect.~\ref{equal} (for which the ETVs are shown in 
Fig.~\ref{f1}). The gray symbols show the osculating elements with a sampling of 
$0.05$~days, and the solid black lines are the digitally filtered mean elements with a 
sampling of $10$~days. We
also recorded the osculating value of the longitude in orbit $\lambda_1$ of
the inner binary and post-processed it using two steps: (i) first, we subtracted
the linearly fit approximation (verifying the slope constant is close to
the previously determined $\bar{n}_1$), and (ii) used the same filtering
procedure to discard terms with short periods from the residual signal. The
result should be close to the $\delta\Lambda$ variable introduced in 
Sect.~\ref{eclipsetiming}. We approximated $\delta\Lambda$ with a few Fourier terms
and checked their amplitudes. This provides information about the level by which
they contribute to the theoretical ETVs.

In the next three sections we conduct this analysis first for two equal-mass binary 
systems ($m_0=m_1$, Sect.~\ref{equal}) and then for a more complicated case of 
an unequal mass binary ($m_0\neq m_1$, Sect.~\ref{nonequal}). The difficulty of
the latter case is due to nonzero contribution of the octupole-coupling, which
is absent in the former case. In order to present nontrivial tests of the theory
and also to justify our limitation to coplanar geometry, we consider compact
triples for which higher-order ETV terms are not negligible. We obviously check
that the systems are long-term stable according to the criteria in \citet{ek1995}
or \citet{ma2001}. In order to demonstrate the role of the nonlinear term 
$-\delta\Lambda$ for ETVs (Eqs.~\ref{ans5} or \ref{ans6}), we analyze in 
Sect.~\ref{resonant} a special configuration in which the inner and outer orbits are
in a 7:1 mean motion resonance.

It is also worth commenting on the small-parameter $\varepsilon$ relation to the amplitude of the ETVs. Recall that $\varepsilon$ defined in (\ref{smfac}) has been inherited from the analysis of \citet{bv2015}. Although appropriate for sorting the decreasing importance of higher multipole terms in the interaction potential (\ref{int}), it implicitly assumes a certain hierarchy in angular momenta of the inner and outer orbits, $L_2>L_1$ in terms of Delaunay momenta. In this respect, particular attention has to be paid to systems with $m_2$ small, for which $\varepsilon$ may formally be even larger than unity. This does not disqualify our results for ETVs obtained in Sect.~\ref{condition}, but one should keep in mind that in systems where $m_2$ is small, the contribution to ETVs may not follow the hierarchy set by increasing powers of $\varepsilon$ with potentially some contributing terms beyond the results reached so far. To be more specific, consider, for instance, triples with $m_0=m_1$ (equal mass binary). Denoting the period and mass ratio parameters by $\pi=P_1/P_2$ and $\mu=m_2/M_2$, we have $\varepsilon=\frac{1}{4}\pi^{1/3}\mu^{-1}(1-\mu)^{2/3}$. On the other hand, amplitude of ETVs obtained in Sect.~\ref{condition} is generally described by a different small parameter $\varepsilon'=\pi^\alpha \mu^\beta(1-\mu)^\gamma$ with a certain set of ``nonnegative" exponents $(\alpha,\beta,\gamma)$ (their values may be fractional, but their sum is always positive integer). For example, the leading quadrupole contribution to ETVs (formally $\sim \varepsilon^3$) is truly of the order $\sim A_{\rm Q}$ and has $(\alpha,\beta,\gamma)=(1,1,0)$, thus $\alpha+\beta+\gamma=2$. More importantly, contributions that are all formally of the order $\varepsilon^6$ may have different $\varepsilon'$ value: (i) ETVs derived from the $\cS_6^1$ generator have $(\alpha,\beta,\gamma)=(2,1,0)$, thus $\alpha+\beta+\gamma=3$, while (ii) those derived derived from the $\cS_6^2$ generator have $(\alpha,\beta,\gamma)=(2,2,0)$, thus $\alpha+\beta+\gamma=4$. The relative contribution to ETVs is set by $\varepsilon'$, and thus the effect of $\cS_6^1$ terms is superior to the other terms of formally $\varepsilon^6$ order. This conclusion is confirmed in the next section.

\subsection{Equal mass binary configuration}\label{equal}
We considered two cases with the same total mass $M_2$ but a different ratio $m_2/M_2$: 
(i) $m_0=2$~M$_\odot$, $m_1=2$~M$_\odot$ and $m_2=4$~M$_\odot$ (case~1), and  (ii) 
$m_0=3.2$~M$_\odot$, $m_1=3.2$~M$_\odot$ and $m_2=1.6$~M$_\odot$ (case~2). In both 
cases, we considered the same values of orbital parameters, namely periods $P_1=4$~days
and $P_2=42$~days. We also set $e_1=0.03$ and $e_2=0.2$, and the common orbital plane 
of the system has $i_1=i_2=80^\circ$ (all being initial osculating values).
We use nonpolar orbits to test dependence of our
results on the $\cI$ parameter (in fact, we have performed simulations with various
$i_1=i_2$ values between $80^\circ$ and $90^\circ$ and found the correspondence between 
the synthetic ETVs and our predictions similar). We also checked that eclipses occur 
for all tested values of $i_1$. To that end, we used the mass-radius relation for
A-type stars in binary systems \citep[e.g.,][]{tetal2010}. For example, for binary 
components with $2$~M$_\odot$ we obtain radii between $1.8-2$~R$_\odot$. With the stellar
masses and orbital periods chosen, we can determine the parameter $\varepsilon$ in 
(\ref{smfac}). We obtain $\varepsilon\simeq 0.143$ in case~1 and $\varepsilon\simeq 0.491$ 
in case~2. However, the $\cS_3^2$ and $\cS_6^1$ ETV terms $\varepsilon'=0.0476$ and 
$\varepsilon'=0.045$ in the case~1, while $\varepsilon'=0.0190$ and $\varepsilon'=0.018$
in the case~2.

Figures~\ref{f1} and \ref{f2} show the comparison between the synthetic ETVs 
(black circles) and the corresponding values of our analytical formulation
Eq.~(\ref{ans6}) with $\Lambda^\pm_{\rm etv}$ and the correction terms 
$[{\bar n}_1\delta t^\pm]$ provided in Eqs.~(\ref{p2corr}) and (\ref{apsicorr}) 
(red stars for primary eclipses and blue stars for secondary eclipses). 
We set $\delta\Lambda$ to zero.
The timespan shown in the upper panel is in each of the two cases comparable or a little
longer than the period of apsidal precession of the inner orbit, allowing us to appreciate
the large-amplitude secular term well approximated with $\mp k_1\cI/\bar{n}_1$ 
(Eq.~\ref{oscucon}). Despite a small eccentricity $e_1$, this effect dominates in amplitude 
due to long-term accumulation. Next in amplitude is the first term in (\ref{lampm13}) 
arising from the quadrupole coupling of the inner and outer orbits. This is not a surprise,
being of the order $\varepsilon^3$ and $\varepsilon'$-class with the smallest 
$\alpha+\beta=2$, it should be the largest of the $P_2$ dependent terms in ETVs. In the 
absence of the octupole effects, the short-period-born term with $\alpha+\beta=3$ is next 
to contribute. Formally, we would expect it to be smaller by a factor $\sim P_1/P_2\simeq 
0.095$. However, in cases~1 and 2, it contributes up to $\simeq 42$\% of the total ETV 
value. The extra amplification occurs (i) in the periastron of the outer orbit, namely a 
factor $\sim (a_2/r_2)^3/\eta_2^3=1.2^3/0.96^{3/2}\simeq 1.8$, and (ii) anomalously large
coefficients expressing dependence on eccentricity $e_1$ of the inner orbit.

In order to justify our assumption $\delta\Lambda=0$, as argued in Appendix~\ref{sec},
we determined this quantity numerically. In particular, we evaluated the osculating
value of $\lambda_1$ with the same $0.01$~day sampling as other orbital elements.
In this case, we stored this series in the computer memory and before applying
the digital filtering procedure as above, we first subtracted the linear representation
of $\lambda_1$ in time. The slope of the linear fit provided the frequency 
$\bar{n}_1$, and we verified that it coincides with sufficient precision with the
value obtained from the sequence of synthetic eclipses. The resulting
zero-average $\lambda_1$ contains primarily the $P_2$ and $P_1$-periodic signal, the
first described already by \citet{har1969} or \citet{sod1975}, while the latter
derived by \citet{xitau} or \citet{bv2018}. However, these effects are already
included in the ETVs described analytically by the $\Lambda^\pm_{\rm etv}$ series. We
thus applied the digital filter described above to remove the orbital periods signal
that eventually provided us with $\delta\Lambda$
introduced in Sect.~\ref{eclipsetiming}. Its
scaled value by $\bar{n}_1$ would be a contribution to the ETV series that is
missing in the analytical results used in Figs.~\ref{f1} and \ref{f2}. The result
for the case~1 triple system is shown in Fig.~\ref{flam}.
As expected from the analytical arguments presented in Appendix~\ref{sec}, the 
signal is very small (few seconds in maximum). As indicated by Eqs.~(\ref{secl1}) and
(\ref{afu}}), its primary frequency is $2(\dot{\omega}_1-\dot{\omega}_2)$.
We verify that the same conclusion is also true for the case~2 system.

Despite a generally good agreement between synthetic ETVs and our analytical formulation,
there are still some differences. In an attempt to understand their origin, we first check
the uncertainty $\delta t'_i$ of synthetic ETVs that originates from the linear fit of
the series $t'_i$ with the linear function $iP+c$. In both cases, it is dominated by 
$\delta c\simeq 0.8$~min and cannot explain the level of difference seen in Figs.~\ref{f1} 
and \ref{f2}. A more detailed analysis revealed that the differences are strongly correlated 
with the periastron passage of the outer orbit. This points to the suspected importance of
the ETV contributions from generators $\cS$ which depend on the mean anomaly $\ell_1$ of the 
binary, represented in our analysis by the only case $\cS_6^1$ already discussed above. 
\begin{figure*}[th!]
 \begin{center}
  \includegraphics[width=0.95\textwidth]{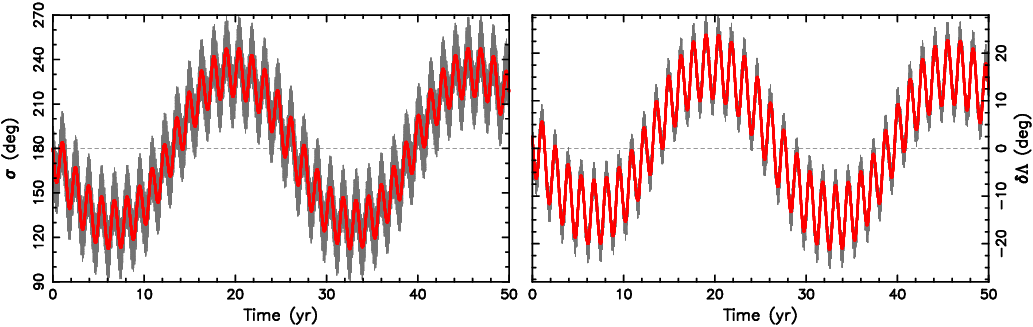}
 \end{center}
 \caption{Left panel: Time dependence of the resonant angle $\sigma=\lambda_1-
  7\lambda_2+6\omega_2$. The gray line is the osculating value. The red line
  represents its long-term behavior, and a signal with periods $\leq P_2$ has
  been digitally filtered from it. Right panel: Time dependence of longitude in orbit
  $\lambda_1$ of the inner binary after removing the linear trend with mean sidereal
  frequency. The gray line is the osculating value. The red line represents
  the long-term behavior, and the signal with periods $\leq P_2$ has been digitally 
  filtered from it. The latter thus corresponds to $\delta\Lambda$ defined in 
  Sect.~\ref{eclipsetiming}. The principal secular libration periods, $26.4$ and
  $1.4$~yr, are projected on the long-term behavior of $\delta\Lambda$.}
 \label{f4sigma}
\end{figure*}
\begin{figure*}[th!]
 \begin{center}
  \includegraphics[width=0.95\textwidth]{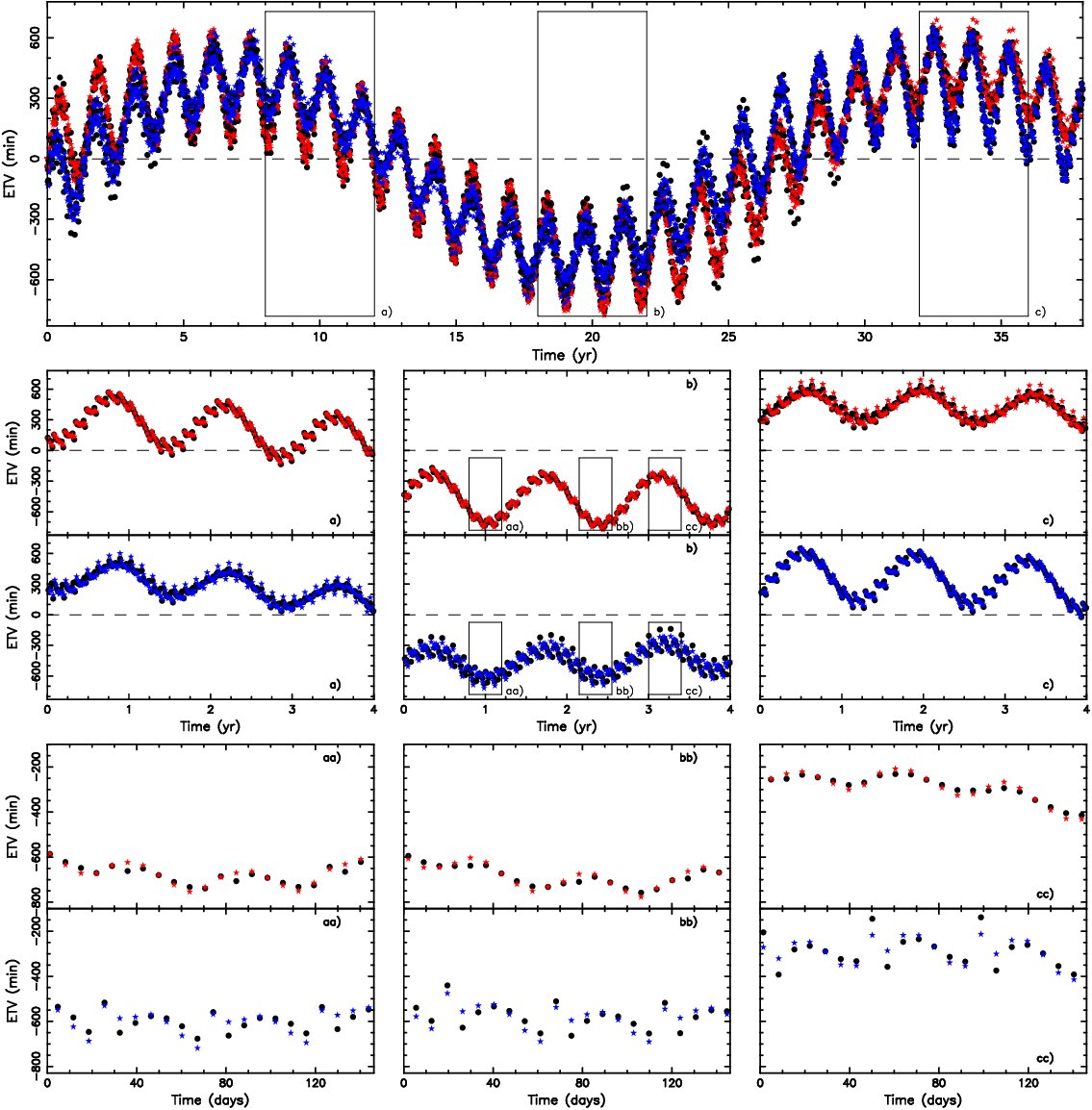}
 \end{center}
 \caption{ETV series for a coplanar triple system with masses $m_0=1$~M$_\odot$, $m_1=1$~M$_\odot$
 and $m_2=1$~M$_\odot$; inner and outer periods of $P_1=7$~days and $P_2=49$~days; inner and outer 
 eccentricities of $e_1=0$ and $e_2=0.2$; and inclination values of $i_1=i_2=80^\circ$ (the small parameter
 in (\ref{smfac}) has a value of $\varepsilon\simeq 0.297$ in this case). The configuration has
 been deliberately chosen to reside in the 7:1 mean motion resonance (Fig.~\ref{f4sigma}). The
 black symbols are ETVs for primary and secondary eclipses determined numerically.
 The red and blue stars are ETVs for primary and secondary eclipses determined using 
 Eq.~(\ref{ans6}), with $\Lambda^\pm_{\rm etv}$ given in Sect.~\ref{condition2} and the $-\delta\Lambda$
 contribution obtained numerically and shown by the red line in the right panel of Fig.~\ref{f4sigma}.
 The upper panel shows the results over $38$~yr, illustrating the dominant contribution from
 resonant effects in $-\delta\Lambda$ with $26.4$ and $1.4$~yr periods and a full amplitude
 exceeding one day. The middle and bottom panels zoom into the shorter time segments highlighted
 by the inset boxes: (i) The middle row covers $4$~yr periods (approximately three times the
 shorter of the resonant periods), and (ii) the bottom row covers $150$~days (approximately three
 times $P_2$ of the outer orbit). The full amplitude of the quadrupole-generated contributions
 in $\lambda_{13}$ and $\lambda_{16}$ are comparable and reach $100$~min. This is because of
 the extreme compactness of the system.}
 \label{f4}
\end{figure*}

To test our hypothesis, we conducted a simple experiment by amplifying the corresponding 
term in $\lambda_{16}$ given by Eqs.~(\ref{l610}) to (\ref{l612}) with an arbitrary fudge 
factor $\varsigma$. We adjusted its value to reach a minimum mismatch between synthetic 
ETVs and those from our analytic formulation and obtained $\varsigma\simeq 1.55$. To see 
the effect, we plot in Fig.~\ref{f1fudge} the extract of the ETV series shown in Fig.~\ref{f1} 
in the bottom left panel labeled a). The highlighted boxes show the outer orbit passages at 
periastron  where the prediction from the theory is most improved (see the right panels on 
Fig.~\ref{f1fudge}). This test hints that a significant part of the persisting mismatch 
between the synthetic ETVs and the theory is due to such contributions from still higher 
order terms. A more detailed analysis of this issue is left for future work.

\subsection{Unequal mass binary configuration}\label{nonequal}
In order to understand the difference between the unequal and equal-mass binary situations, 
we choose the parameters of the former close to the case~1 binary discussed in Sect.~\ref{equal}. 
The only difference is in masses $m_0$ and $m_1$, which are now $m_0=3$~M$_\odot$ and 
$m_1=1$~M$_\odot$. The mass of the third star $m_2=4$~M$_\odot$, inner and outer periods 
$P_1=4$~days and $P_2=42$~days, inner and outer eccentricities $e_1=0.03$ and $e_2=0.2$, 
and inclination $i_1=i_2=80^\circ$ are as before. The small parameter in (\ref{smfac}) has 
a value $\varepsilon\simeq 0.108$ in this case.

The case of an unequal mass binary implies two new features: (i) the Fourier representation of 
${\bf z}_1=k_1+\imath\,h_1$ now contains a mix of proper and forced terms (Appendix~\ref{sec}) 
which determines a more complex behavior of the secular part of the ETV, and (ii) $P_2$-periodic
ETV terms now contain a contribution of the octupole coupling (Eq.~\ref{lampm15}). The comparison
between the osculating and mean values of the non-singular eccentricity variables ${\bf z}_1$ and 
${\bf z}_2$ is shown in Fig.~2 of the supplementary material mentioned in the Data availability
section.
The period of the proper and forced terms in ${\bf z}_1$ are $1.6$~yr and $34.2$~yr (the latter being 
the proper period of ${\bf z}_2$). Both periods directly appear in the long-term behavior of ETVs, 
whose series associated with the primary eclipses is shown in Fig.~\ref{f3} (the secondary eclipse 
ETVs are shown in Fig.~3 of the supplementary material). Since the set of parameters 
$(P_1,P_2,m_2,M_2)$ is the same as in case~1 of Sect.~\ref{equal}, the principal part of the
quadrupole ETVs is the same and has an amplitude of about $30$~min (the $k_1$ and $h_1$ related
terms are different but of a small amplitude). This is followed by the octupole contribution to
ETV formally in the $\varepsilon'$ class of $\alpha+\beta+\gamma=3$. However, since the period and
mass ratio values $P_1/P_2$ and $m_2/M_2$ are not too small, and the principal quadrupole 
contribution in (\ref{lampm13}) contains outer eccentricity $e_2$ as a multiplicative factor, 
the amplitude of the octupole ETV contribution is large ($\simeq 9$~min). Next in the hierarchy 
is the short-period quadrupole contribution (\ref{lampm16}) with an amplitude of $\simeq 8$~min.

As in Sect.~\ref{equal}, we inspected the ETV contribution $-\delta\Lambda/
\bar{n}_1$ of the nonlinear part of the mean longitude in orbit by a direct
numerical approach. Here, the effect has an expected period of $1.6$~yr from
the octupole contribution in (\ref{secl1}) and the amplitude is $\simeq 0.06$~min,
again negligibly small. In order to demonstrate a situation in which this term will
contribute to ETVs significantly, we turn in our last example to a special orbital
configuration characterized by the mean motion resonance of the inner and outer
orbits. This is a rather exceptional situation and, to our knowledge, only the recently discovered
compact triple TIC~366240660 has been reported in this state \citep[with a suprisingly high-order
resonance 13:1, see][]{rap2026}. However, as powerful spaceborne surveys continue to provide
observations with unprecedented accuracy, more such configurations will be certainly
discovered in the decades to come.

\subsection{Resonant ETVs}\label{resonant}
We assume a triple system with the following parameters: (i) all masses equal 
$m_0=m_1=1$~M$_\odot$ and $m_2=1$~M$_\odot$, (ii) initial osculating orbital periods
$P_1=7$~days and $P_2=49$~days, locating the system in the 7:1 mean motion resonance,
(iii) initial osculating orbital eccentricities $e_1=0$ and $e_2=0.2$, and the common 
orbital plane of the system with $i_1=i_2=80^\circ$ (for definiteness, all other angular
elements are set to zero except for the mean anomaly of the outer orbit, which is $\ell_1=180^\circ$).
We numerically propagated the system as above, but now pay special attention to the
behavior of the principal resonant angle%
\footnote{We note that the linear approach to the resonant interaction
 of the inner and outer orbits, based on simple averaging of the
 fast variables of the Hamiltonian, entails the term $2\sigma$ rather
 than $\sigma$ at the quadrupole level \citep[see, e.g.,][]
 {mardling2013,bb2026}. However, the behavior of $2\sigma$ is qualitatively
 similar to $\sigma$ shown in the left panel of Fig.~\ref{f4sigma}
 with the stationary center shift to $\sigma_0=0^\circ$.}
$\sigma=\lambda_1-7\lambda_2+6\omega_2$ 
(monitoring also other multiplets that differ from $\sigma$ by $k(\omega_1-\omega_2)$ with
$k=1,\ldots,6$), and (ii) the nonlinear part in $\lambda_1$, especially its secular component 
characterized with periods $\geq P_2$ constituting the basis for $\delta\Lambda$. The results
are shown in Fig.~\ref{f4sigma}. The left panel confirms the resonant configuration of the
system as the resonant angle $\sigma$ librates about an equilibrium at $\sigma_0=180^\circ$.
Fourier analysis reveals two principal secular periods involved, namely $26.4$ and 
$1.4$~yr. The first is
the proper libration period, while the latter arises from coupling to evolution of the
$\omega_2-\omega_1$ secular angle. The nonlinear part in $\lambda_1$ reflects the behavior of
$\sigma$: apart from terms with period $P_2$ (and its fractions), it also contains large-amplitude
contributions at secular periods $26.4$ and $1.4$~yr. Those enter into the behavior of $\delta\Lambda$.

Figure~\ref{f4} shows a comparison between the synthetic series of ETVs for primary and
secondary eclipses (black symbols) and the semi-analytical values given by Eq.~(\ref{ans6}).
Admittedly, the analytical part developed in Sect.~\ref{condition2} does not include 
resonant terms with periods $\leq P_2$. Future work has to determine whether such terms exist
and contribute to a small mismatch between synthetic and semi-analytic ETV values in
Fig.~\ref{f4}. Despite this potential caveat, we observe that the broad features are well
captured. In particular, the $26.4$ and $1.4$~yr periodic terms in $\delta\Lambda$ represent now
the largest-amplitude contribution to ETVs (upper and middle panels), superseding even the
usually largest apsidal term in $\lambda_{10}$. The largest contribution due
to the physical interaction of the inner and outer orbits in $\lambda_{13}$ has now a full
amplitude of $\simeq 100$~min and is only noticed in the bottom panels. Interestingly, the
system compactness at this point is such that the contribution from the $\lambda_{1601}$ term
nearly rivals in amplitude the contribution due to the $\lambda_{130}$ term. A part of the mismatch
between the synthetic ETVs and the theoretical prediction may thus also be due to
the missing higher-order contributions (as hinted before).

Despite the issues in quantitative comparison between the numerical model and theory, the
latter illustrates well the major qualitative difference from the examples given in
Sects.~\ref{equal} and \ref{nonequal}. While previously the ETV values for the primary and
secondary eclipses were mirrored (due to the dominant contribution of the apsidal $\lambda_{10}$ term
linear in $e_1$), in the present case ETVs at primary and secondary eclipses walk together
in a correlated way. This is due to the dominance of the $\delta\Lambda$ contribution.
Triple systems whose observed ETVs reveal this property are therefore distinct by their
resonant state \citep[such as discussed in][]{rap2026} or similar unconventional
configuration resulting in a large nonlinear and secular contribution in longitude in
orbit of the eclipsing binary.

\subsection{Additional tests}
The results of additional simulations are discussed in the supplementary material 
mentioned in the Data avilability section. In particular,
we explore the role of changing several fundamental parameters entering definition
of $\varepsilon'$, namely (i) $\pi=P_1/P_2$, which is an expression of the system
compactness, (ii) $\mu=m_2/M_2$, which sets the importance of the perturbing star,
and (iii) the effect of changing eccentricities $e_1$ and $e_2$.

\section{Conclusions}\label{concl}
We have developed a novel semi-analytical approach to computing ETVs in coplanar triple systems that arise from mutual gravitational
perturbations \citep[third-body or dynamical ETVs in the 
terminology of][]{borko2022}. The method is intimately linked to our
previous analysis of the secular 
motion of the triple systems, as it makes use of the information included
in the transformation
between the osculating and secular models. The ETVs are expressed analytically
but need to be 
complemented by a numerical integration of the secular model. Since the latter
task is computationally 
fast, the multidimensional parameter space of the triple system may be explored
efficiently. Many of
the eclipsing binaries have very small orbital eccentricities. For that reason,
we used non-singular
orbital elements $k_1=e_1\cos \omega_1$ and $h_1=e_1\sin \omega_1$ instead of the eccentricity
$e_1$ and the argument of pericenter $\omega_1$ (the use of $k_1$ and $h_1$ obviously does not 
compromise the application of our results even for systems with a large $e_1$). 
The inclination of the 
binary may be arbitrary, but it must satisfy the existence of eclipses.

The perturbing function representing the mutual gravitational effects between the binary and the motion 
of the third star was developed in a multipole series. From the standpoint of perturbation theory 
tools, the Hamiltonian that describes the motion of the system is organized in powers of a presumably
small parameter $\varepsilon$ given by the ratio of Delaunay momenta of the binary and the orbit
of the third star. In this work, we evaluated the ETVs at the power $\varepsilon^6$ and kept the 
third-order eccentricity terms at the principal $\varepsilon^3$ and $\varepsilon^5$ levels
(quadrupole and octupole interactions) and the second-order terms at a higher level of 
$\varepsilon^6$. Although the hierarchy of various terms in powers of $\varepsilon$ is inherited
from the previously published secular theory of the triple system, we introduced yet another 
small parameter, $\varepsilon'=(P_1/P_2)^\alpha (m_2/M_2)^\beta (1-m_2/M_2)^\gamma$, directly 
related to the amplitude of the ETV contributions. Our analytical formulation of ETVs completes
the level $\alpha+\beta+\gamma=3$ and provides new contributions at $\alpha+\beta+\gamma=4$ 
(although some smaller terms at this level are missing).

The conceptual clarity of our approach, in particular the use of the mean orbital elements that
allow the separation of the short- and medium-periods, $P_1$ and $P_2$, from secular periods, makes
it possible to readily extend our results along two directions. First, the coplanarity of the triple
system may be abandoned, and the results in Sect.~\ref{condition2} can be generalized to fully
three-dimensional configurations. Undoubtedly, quite more involved algebraic manipulations
will be needed in this case, but we note that Appendix~\ref{apps} contains the generating
functions up to $\cS_6^1$ already available for this task. Secondly, keeping the assumption of
coplanarity of the system, the higher-order effects of the gravitational interaction between
the inner binary and the third star have to be determined. The tests presented in Sect.~\ref{exam}
and in the supplementary material indicate that this is needed for the most compact
triples known today. In fact, the problem involves two tasks: (i) extending 
the analytic formulation from Sect.~\ref{condition} to higher-order terms (i.e.,
larger values of $i_{\rm max}$ and $j_{\rm max}$ in the series representation
of $\Lambda^\pm_{\rm etv}$) and (ii) accordingly also extending the secular
model of \citet{bv2015} used in Appendix~\ref{sec}.

As to the second task (ii), in this paper we circumvented the need to propagate the secular
system for mean orbital elements through digital filtering of osculating orbital elements
obtained by full fledge numerical propagation of the triple system. This allowed us to
test the analytical results of our ETV formulation -- task (i) above -- in a fairly controlled
way. In real life, though, the mean orbital elements of the system have to be obtained by
the numerical propagation of the appropriately accurate secular system
and the physical parameters
of the stars adjusted. The latter may use standard optimization techniques, while the former
is yet to be formulated. This is because the existing secular models of the triple stars
lack the needed accuracy \citep[including][]{bv2015}. Our tests indicate that the short-period
terms up to the order $\varepsilon^{12}$ need to be eliminated to reach the goal.
This task, within the Hamiltonian formulation, remains for future work. In this
context, we note the parallel approach developed by \citet{will2017,will2021} and \citet{cw2024},
whose analysis and implementation is also left for future work.

{On the other hand, we admit that the principal role of the semianalytic
formulation of ETVs could remain in helping preconstrain model parameters prior
to a fully fledged numerical model being applied. This is because the root-mean-square
differences between the epochs of the synthetic eclipses and their computed values
for compact triple systems may still be larger than the observational accuracy provided
by Kepler or TESS data even after the considerable effort outlined above improves the
theory. At this moment, we note they amount to $\sim 4.5$~minutes when
evaluated over the $3.5$~year interval shown in Fig.~\ref{f1} in the Case~1
system of Sect.~\ref{equal} and to $\sim 1$~minute when evaluated over the $5.5$~year
interval shown in Fig.~\ref{f2} in the more favorable Case~2 (the reported values
combine both primary and secondary eclipses). In the Case~3 presented in Sect.~\ref{nonequal},
the root-mean-square differences between the synthetic and computed ETVs for primary
eclipses are $\sim 4.8$~minutes over the $40$~year interval shown in Fig.~\ref{f3}.}

A particular achievement of this paper consists of the introduction and recognition the role of
the nonlinear part $\delta\Lambda$ of the binary's mean longitude in orbit $\lambda_1$ for
ETVs. Although in most situations this contribution is rather small, we found it represents
a key element in ETVs of triples in which the motion of the inner and outer orbits is in
the mean motion resonance. In Sect.~\ref{resonant} we illustrated the case using a numerical
model. Here again, the adequately accurate secular model extended by the effects of the resonance
needs to be developed in future work. In addition, future analysis has to reveal any possible
resonant contributions to ETVs with periods $\leq P_2$ that would complement their formulation
given in Sect.~\ref{condition2}.

\section*{Data availability}
The supplementary material may be found in a Zenodo repository at
\url{https://doi.org/10.5281/zenodo.24464538}, or 
\url{https://sirrah.troja.mff.cuni.cz/~davok/etvs_supplementary.pdf} or
\url{https://www.astro.amu.edu.pl/files/SUPPLT/etvs_supplementary.pdf}.

\begin{acknowledgements}
 {We thank the referee for suggestions that helped improve the original
  manuscript.} The work of DV was supported by the Czech Science Foundation (grant
  25-16507S).
\end{acknowledgements}

\bibliographystyle{aa} 

\onecolumn
\begin{appendix}

\section{Explicit form of the generating function $\cS$}\label{apps}
In this Appendix, we use the results of \citet{bv2015} and provide expressions of the 
multipole components ${\cal U}_n$ of the interaction potential (\ref{int}) and the
corresponding parts $\cS_n$ of the generating function (\ref{genf}) in vector elements \citep[sometimes also referred to as Milankovich variables, e.g.,][and references therein]{br2005,rs2014}. These orbital parameters make use of the normalized angular momentum and Laplace-Runge-Lenz vectors instead of the Delaunay $(G,H,g,h)$ set. Our results may thus be used in a general situation of noncoplanar orbits in the future work, while in this paper we impose complanarity conditions in the final results. Thus, both inner and outer orbits are described with $(L_j,\vv{e}_j,\vv{K}_j,\ell_j)$ ($j=1,2$) in which the Delaunay momentum $L_j$ is also directly related to semimajor axis $a_j$ using
\begin{equation}\label{Ldef}
 L_j = m_j' \sqrt{k^2 M_j a_j} = m_j' n_j a_j^2.
\end{equation}
The vector elements read
\begin{equation}
 \vv{K}_j  = \frac{1}{L_j} \left(\vv{r}_j \times \vv{p}_j\right), \quad
 \vv{e}_j = L_j\frac{ \vv{p}_j \times \vv{K}_j }{k^2 (m'_j)^2 M_j} -
  \frac{\vv{r}_j}{r_j}. \label{eveckvec}
\end{equation}
The apparent over-dimensionality of the orbital elements is reduced with two constraints
\begin{equation}\label{constr}
 \vv{e}_j\cdot \vv{K}_j = 0 ,\qquad \vv{e}_j^2 + \vv{K}_j^2 = 1,
\end{equation}
and the non-singular nature of both $\vv{e}_j$ and $\vv{K}_j$. The coplanarity of the inner and outer orbits in the triple system also implies $\vv{e}_1\cdot \vv{K}_2=\vv{e}_2\cdot \vv{K}_1 = 0$ and $\vv{K}_1\cdot \vv{K}_2=\eta_1\eta_2$. In the main part of the paper we thus assume prograde motion of the third star with respect to the binary, but see Appendix~\ref{appa} for a brief discussion of the retrograde case.

\subsection{Terms of the order $\varepsilon^3$: Quadrupole interaction}\label{quad}
The leading ETV contribution originates in normalization of the quadrupole interaction between the binary and the outer star in the system. This is related to the zero-average generator
\begin{equation}\label{S23}
 \cS^2_3 = \bar{\cS}^2_3 - \left\langle \bar{\cS}^2_3 \right\rangle,
\end{equation}
with
\begin{equation}\label{S23bar}
  \bar{\cS}^2_3 = \frac{1}{n_2} \int \left( \left\langle \mathcal{U}_2\right\rangle_1
  - \left\langle \mathcal{U}_2 \right\rangle \right)\,\mathrm{d}\ell_2.
\end{equation}
We recall the averaging scheme for any function $F(\vv{x})$ ($j=1,2$)
\begin{equation}\label{ave}
  \langle F\left(\vv{x}\right)\rangle_j = \frac{1}{2\pi}\int_0^{2\pi} F \,d\ell_j, \quad \langle F\left(\vv{x}\right)\rangle = \langle\langle F\left(\vv{x}\right)\rangle_1\rangle_2.
\end{equation}
\citet{bv2015} expressed
\begin{equation}
 \left\langle \mathcal{U}_2 \right\rangle_1  = \frac{C_2}{6\eta_2^2}
  \left(\frac{a_2}{r_2}\right)^2\left[ F_0 + \sum_{q=1}^3 q \left( F_q^\prime\cos{q f_2}
  - F_q \sin{q f_2}\right) \right], \label{u21}
\end{equation}
where $f_2$ is the true anomaly of the outer orbit,
\begin{equation}
 C_2  =  \frac{3}{8}\, k^2\, \frac{m_2M_1}{a_2}\,X_0X_1\,\left(\frac{a_1}{a_2}
  \right)^2, \quad F_0  =   2\left(1-6e_1^2+3\Psi_2\right),  \label{const2f0}
\end{equation}
and
\begin{equation}
 \begin{array}{ll}
  F_1 = -6e_2\Theta_2, & F_1^\prime = -e_2\left(1-6e_1^2-3\Psi_2+3\Phi_2\right), \\
  F_2 = -6 \, \Theta_2, & F_2^\prime = -\;3\,\left(1-6e_1^2+\phantom{3}\Psi_2+
   \phantom{3}\Phi_2\right), \\
  F_3 = -2e_2\Theta_2, & F_3^\prime = -e_2\left(1-6e_1^2+\phantom{3}\Psi_2+
   \phantom{3}\Phi_2\right),
 \end{array} \label{fi}
\end{equation}
depending on a fundamental set of functions $\Psi_2$,
$\Phi_2$ and $\Theta_2$ given by
\begin{equation}
 \Psi_2 = \frac{\cB_2^{5,1}}{\eta_2^2}, \quad
 \Phi_2 = \frac{2\cB_1^{5,1}}{e_2^2}, \quad
  \Theta_2 =\frac{1}{e_2^2\eta_2}\left[ 5\left( \vv{e}_1 \cdot
  \vv{e}_2\right) \, \vv{e}_1    - \left( \vv{K}_1\cdot \vv{e}_2\right)
 \, \vv{K}_1 \right] \cdot \left(\vv{e}_2 \times \vv{K}_2\right),
 \label{psi2phi2chi2} 
\end{equation}
in which we abbreviate ($n$ and $m$ being integer numbers)
\begin{equation}
 \cB_1^{n,m} = n\left( \vv{e}_1 \cdot \vv{e}_2\right)^2
  - m\left( \vv{K}_1\cdot \vv{e}_2\right)^2, \quad
 \cB_2^{n,m} = n\left( \vv{e}_1 \cdot \vv{K}_2\right)^2
  - m\left( \vv{K}_1\cdot \vv{K}_2\right)^2. \label{bra12}
\end{equation}
Subtracting the complete average
\begin{equation}
 \cK_6=\left\langle \mathcal{U}_2 \right\rangle  = \frac{C_2}{6\eta_2^3}\,F_0,  \label{k2}
\end{equation}
and performing the integration (\ref{S23bar}), \cite{bv2015} obtained
\citep[compare also with Eqs.~(8) and (9) in][]{har1969}
\begin{equation}
 \bar{\cS}^2_3 = \frac{C_2}{6 n_2\eta_2^3}\left[ F_0\left(f_2-\ell_2\right)
  + \sum_{q=1}^3 \left( F_q\cos{q f_2} + F_q^\prime\sin{q f_2} \right)\right],
  \label{s32}
\end{equation}
Similarly, averaging $\bar{\cS}_3^2$
\begin{equation}
 \left\langle \bar{\cS}^2_3 \right\rangle = 
  \frac{C_2}{6 n_2\eta_2^3} \sum_{q=1}^3 F_q \left\langle \cos{q f_2} \right\rangle_2
  = - \frac{C_2}{6 n_2\eta_2^3} \sum_{q=1}^3 F_q W_q\left(e_2\right)\label{s32a}
\end{equation}
one finally has the full $\cS_3^2$ at hand (the eccentricity-dependent functions
$W_q$ are given in Eq.~(\ref{Wgen})).

Evaluation of the Poisson brackets (\ref{order3}) to (\ref{order6}) requires
differentiation of the generating function
with respect various Delaunay elements. In this respect we note that the 
determination of $\partial\cS/\partial L_1$ has two contributions: (i) the
first arising from the dependence of $\cS$ on the semi-major axis $a_1$ of $C_2$
in (\ref{const2f0}), and (ii) the second due to the dependence of $\cS$ on 
eccentricity $e_1$. Evaluation of the former requires 
\begin{equation}\label{c2parl1}
 \frac{1}{\eta_2^3}\frac{\partial C_2}{\partial L_1} = \frac{4}{\eta_2^3}\frac{C_2}{L_1}= \frac{3}{2}\frac{n_2^2}{n_1} \frac{m_2}{M_2\eta_2^3}= \frac{3}{2} n_2\,A_{\rm Q} .
\end{equation}

\subsection{Terms of the order $\varepsilon^5$: Octupole interaction}\label{octu}
The subsequent contribution to ETVs in terms of the $\varepsilon$ hierarchy stems from the octupole interaction between the binary and the third star, and originates from the $\cS_5^2$ generator
\begin{equation}\label{S25}
 \cS^2_5 = \bar{\cS}^2_5 - \left\langle \bar{\cS}^2_5 \right\rangle,
\end{equation}
with
\begin{equation}
  \bar{\cS}^2_5 = \frac{1}{n_2} \int \left(  \left\langle \mathcal{U}_3
   \right\rangle_1 - \left\langle \mathcal{U}_3 \right\rangle \right)\, \mathrm{d}\ell_2.
\end{equation}
Following the same approach as for the quadrupole interaction in the previous Section, we obtained
\begin{equation}
 \left\langle \mathcal{U}_3 \right\rangle_1  = \frac{4 C_3}{3\eta_2^4}
  \left(\frac{a_2}{r_2}\right)^2\left[ G_0 + \sum_{q=1}^5 q \left( G_q^\prime\cos{q f_2}
  - G_q \sin{q f_2}\right) \right], \label{u31}
\end{equation}
with
\begin{equation}
 C_3  =   \frac{5}{8}\,\left(X_0-X_1\right) \frac{a_1}{a_2}\, C_2,  \quad
 G_0  =   e_2\left(\Phi_3-\Psi_3\right), \label{const3g0}
\end{equation}
and
\begin{equation}
 \begin{array}{ll}
  G_1 = -\Theta_3\left(1+\frac{e_2^2}{2}\right)+\Sigma_3\left(1+\frac{e_2^2}{4}\right), &  G_1^\prime = \Phi_3\left(1+\frac{3e_2^2}{4}\right)- 
  \Psi_3\left(1+\frac{e_2^2}{2}\right), \\
  G_2 = -e_2\Theta_3+\frac{e_2}{2}\Sigma_3, &  G_2^\prime = \frac{e_2}{2}\Phi_3, \\
  G_3 = -\frac{1}{3}\Theta_3\left(1+\frac{3e_2^2}{4}\right)+\frac{e_2^2}{12}\Sigma_3, &   G_3^\prime = \frac{e_2^2}{12}\Phi_3+\frac{1}{3}\Psi_3\left(1+\frac{e_2^2}{4}\right), \\
  G_4 = -\frac{e_2}{4}\Theta_3, &  G_4^\prime = \frac{e_2}{4}\Psi_3, \\
  G_5 = -\frac{e_2^2}{20}\Theta_3, & G_5^\prime = \frac{e_2^2}{20}\Psi_3. \\
 \end{array} \label{gi}
\end{equation}
These coefficients depend on a fundamental set of functions $\Psi_3$,
$\Phi_3$, $\Theta_3$ and $\Sigma_3$ given by
\begin{eqnarray}
 \Phi_3 &\!\!\!=\!\!\!& \frac{\left(\vv{e}_1 \cdot \vv{e}_2\right)}{e_2^3}\left\{5\cB_1^{7,3}+
  3e_2^2\left(1-8e_1^2\right)\right\}, \label{phi3} \\
 \Psi_3 &\!\!\!=\!\!\!& \frac{5\left(\vv{e}_1 \cdot \vv{e}_2\right)}{4e_2^3\eta_2^2}
  \left\{4\eta_2^2\cB_1^{7,3}+3e_2^2\cB_2^{7,1}+ 3e_2^2\eta_2^2\left(1-8e_1^2\right)\right\}-
  \frac{15}{2}\frac{\left(\vv{e}_1 \cdot \vv{K}_2\right)\left(\vv{e}_2 \cdot
   \vv{K}_1\right)\left(\vv{K}_1 \cdot \vv{K}_2\right)}{e_2\eta_2^2} , \label{psi3} \\
  \Sigma_3 &\!\!\!=\!\!\!& \frac{\left[\vv{e}_1 \cdot \left(\vv{K}_2\times\vv{e}_2\right)
   \right]}{e_2^3\eta_2^3}\left\{5\eta_2^2\cB_1^{7,3}+5e_2^2\cB_2^{7,3}+
   2e_2^2\eta_2^2\left(6-13e_1^2\right)\right\}, \label{sigma3} \\
  \Theta_3 &\!\!\!=\!\!\!& \frac{5\left[\vv{e}_1 \cdot \left(\vv{K}_2\times\vv{e}_2\right)
    \right]}{4e_2^3\eta_2^3} \left\{4\eta_2^2\cB_1^{7,3}+e_2^2\cB_2^{7,9}+ e_2^2\eta_2^2
   \left(9-16e_1^2\right)\right\}+
  \frac{15}{2}\frac{\left[\vv{K}_1 \cdot \left(\vv{K}_2\times\vv{e}_2\right)\right]
   \left(\vv{e}_1 \cdot \vv{K}_2\right)\left(\vv{K}_1 \cdot \vv{K}_2\right)}{e_2\eta_2^3}
  . \label{theta3} 
\end{eqnarray}
As above, the complete average $\left\langle \mathcal{U}_3 \right\rangle$ is easily
obtained from (\ref{u31}), leading to
\begin{equation}
 \cK_8=\left\langle \mathcal{U}_3 \right\rangle  = \frac{4C_3}{3\eta_2^5}\,G_0, \label{k3}
\end{equation}
as well as the principal part of the generator
\begin{equation}
 \bar{\cS}^2_5 = \frac{4 C_3}{3 n_2\eta_2^5}\left[ G_0\left(f_2-\ell_2\right) + \sum_{q=1}^5
  \left( G_q\cos{q f_2} + G_q^\prime\sin{q f_2} \right)\right]. \label{s3}
\end{equation}
Its average part reads
\begin{equation}
 \left\langle \bar{\cS}^2_5 \right\rangle =
  \frac{4C_3}{3 n_2\eta_2^5} \sum_{q=1}^5 G_q \left\langle \cos{q f_2} \right\rangle_2
  = - \frac{4C_3}{3 n_2\eta_2^5} \sum_{q=1}^5 G_q W_q\left(e_2\right) \label{s25a}
\end{equation}
helping to complete the $\cS_5^2$ generator in (\ref{S25}). Determination of the associated ETVs profits from
\begin{equation}\label{c3parl1}
 \frac{1}{\eta_2^3}\frac{\partial C_3}{\partial L_1} = \frac{45}{32}\frac{n_2^2}{n_1}
  \frac{m_2}{M_2\eta_2^3}\left(X_0-X_1\right) \frac{a_1}{a_2} = \frac{45}{32} n_2\left(X_0-X_1\right)
 \frac{a_1}{a_2}\,A_{\rm Q} .
\end{equation}

\subsection{Terms of the order $\varepsilon^6$: Short-period quadrupole interaction}\label{quad2}
Next we consider the leading generator depending on the period $P_1$ of the inner orbit, namely $\cS_6^1$ defined by
\begin{equation}\label{S16}
 \cS^1_6 = \bar{\cS}^1_6 - \left\langle \bar{\cS}^1_6 \right\rangle_1
\end{equation}
and
\begin{equation}\label{S16bar}
 \bar{\cS}^1_6 = \frac{1}{n_1} \int \left( \mathcal{U}_2  - \left\langle \mathcal{U}_2
  \right\rangle_1 \right)\,\mathrm{d}\ell_1.
\end{equation}
A straightforward algebra leads to
\begin{equation}
 \mathcal{U}_2  = -\frac{2}{3} C_2 \left(\frac{a_2}{r_2}\right)^3\left(\frac{a_1}{r_1}\right)
  \left[ \bar{F}_0 + \sum_{q=1}^3 q \left( \bar{F}_q^\prime\cos{q u_1}
  - \bar{F}_q \sin{q u_1}\right) \right], \label{u2}
\end{equation}
where $u_1$ denotes the eccentric anomaly of the inner orbit,
\begin{equation}
 \bar{F}_0 = 15\left(\vv{e}_1\cdot \vv{n}_2\right)^2- 3\left(\vv{K}_1
  \cdot \vv{n}_2\right)^2+1-6e_1^2,\label{f0b}
\end{equation}
and
\begin{equation}
 \begin{array}{ll}
 \bar{F}^\prime_1 = -\frac{3e_1}{2}\left[\frac{10}{e_1^2}\left(\vv{e}_1
  \cdot \vv{n}_2\right)^2\left(1+\frac{e_1^2}{2}\right)- \left(\vv{K}_1
  \cdot \vv{n}_2\right)^2-3-2e_1^2\right], &
 \bar{F}_1  = \frac{15}{e_1}\left(\vv{e}_1\cdot \vv{n}_2\right)
  \left[\left(\vv{K}_1\times \vv{e}_1\right)\cdot \vv{n}_2\right],\\
 \bar{F}^\prime_2 = \frac{3}{2}\left[\frac{2}{e_1^2}\left(\vv{e}_1
  \cdot \vv{n}_2\right)^2\left(1+\frac{e_1^2}{2}\right)+ \left(\vv{K}_1
  \cdot \vv{n}_2\right)^2-1\right], &
 \bar{F}_2 = -\frac{3}{e_1^2}\left(1+e_1^2\right)\left(\vv{e}_1\cdot
 \vv{n}_2\right)\left[\left(\vv{K}_1\times \vv{e}_1\right)\cdot \vv{n}_2\right],\\
 \bar{F}^\prime_3 = -\frac{e_1}{6}\left[\frac{6}{e_1^2}\left(\vv{e}_1
  \cdot \vv{n}_2\right)^2\left(1-\frac{e_1^2}{2}\right)+3 \left(\vv{K}_1
  \cdot \vv{n}_2\right)^2-3+2e_1^2\right], &
 \bar{F}_3 = \frac{1}{e_1}\left(\vv{e}_1\cdot \vv{n}_2\right)
  \left[\left(\vv{K}_1\times \vv{e}_1\right)\cdot \vv{n}_2\right],
 \end{array} \label{fcoef}
\end{equation}
where the unit vector $\vv{n}_2=\vv{r}_2/r_2$ is directed towards the outer star in the 
system. The structure of the potential $\mathcal{U}_2$ in (\ref{u2}) simplifies averaging
\begin{equation}
 \langle\mathcal{U}_2\rangle_1  = -\frac{2}{3} C_2 \left(\frac{a_2}{r_2}\right)^3 
 \bar{F}_0, \label{u2ave}
\end{equation}
and allows us to easily compute (\ref{S16bar}) with the result
\begin{equation} \label{S61bara}
 \bar{\cS}^1_6  = -\frac{2}{3} \frac{C_2}{n_1} \left(\frac{a_2}{r_2}\right)^3
  \sum_{q=1}^3 \left[ \bar{F}_q\cos{q u_1}+\left(\bar{F}_q^\prime +e_1\bar{F}_0\delta_{q1} 
  \right) \sin{q u_1}\right].
\end{equation}
These are identical to $\cH^\ast_1$ and $S_1$ in (B10) and (B11) of 
\citet{lei2025} and also agree with (4) and (5) in \citet{har1969} (which
provides a less general formulation in a specific Laplacian reference frame). 
Subsequently, further averaging is again straightforward
\begin{equation} \label{S61barave}
 \left\langle\bar{\cS}^1_6 \right\rangle_1 = \frac{1}{3} \frac{C_2}{n_1}
  \left(\frac{a_2}{r_2}\right)^3 e_1 \bar{F}_1. 
\end{equation}
This completes $\cS_6^1$ in (\ref{S16}).

\subsection{Terms of the order $\varepsilon^6$: Higher-order quadrupole
 interaction}\label{qq6}
The last generator we consider in this work, namely $\cS_6^2$, is again of
the order $\varepsilon^6$. Similarly to $\cS_3^2$ and $\cS_5^2$, $\cS_6^2$
is also independent of phase along the inner orbit, and reads
\begin{equation}
 \cS^2_6 = \bar{\cS}^2_6 - \left\langle \bar{\cS}^2_6 \right\rangle,
\end{equation}
where \citep[see Eq.~(A28) in ][]{bv2015}
\begin{eqnarray} \label{s62}
 \bar{\cS}^2_6 &\!\!\!\!=\!\!\!\!& \frac{1}{2 n_2} \int \left( \left\{\cK_6,\cS^2_3
  \right\}_1 + \left\langle\left\{ \mathcal{U}_2 , \cS^2_3 \right\}_1\right\rangle_1
  - \left\langle \left\{ \mathcal{U}_2 , \cS^2_3 \right\}_1
  \right\rangle  \right)\,\mathrm{d}\ell_2. \nonumber \\ & &
\end{eqnarray}
The absence of $\ell_1$ in $S_3^2$ (Eqs.~\ref{s32} and \ref{s32a}) implies that the second 
and third terms in the integrand of (\ref{s62}) can be rewritten as $\left\langle\left\{ 
\mathcal{U}_2 , \cS^2_3 \right\}_1\right\rangle_1 = \left\{ \left\langle\mathcal{U}_2\right
\rangle_1 , \cS^2_3 \right\}_1$ and $\left\langle \left\{ \mathcal{U}_2 , \cS^2_3 \right\}_1
\right\rangle = \left\langle \left\{ \left\langle\mathcal{U}_2\right\rangle_1 , \cS^2_3
\right\}_1 \right\rangle_2$.
The algebra needed to evaluate $\cS_6^2$ is straightforward, but rather lengthy,
and we do not display it fully. In addition, we restrict ourselves here to the case
of the planar triple, leaving the general formulation for future work. We
obtained
\begin{equation}\label{s62planar}
 \cS^2_6 =\frac{5 C_2^2}{n_1 a_1^2 m'_1 n_2^2}\frac{ e_1^2 \eta_1}{\eta_2^6}
  \biggl(\cC_{60} + \cC_6 \cos{2 \omega_1} + \cS_6 \sin{2 \omega_1}\biggr),
\end{equation}
where
\begin{eqnarray}
 \cC_{60} & = &   -\frac{5}{18} \biggl\{6 \left(3 + 2 e_2^2\right) \cM_2 + 3 e_2
  \Bigl[8 - 4 e_2^2 - W_2\left(e_2\right)\Bigr] \sin{f_2} + 
   3 \Bigl[ e_2^2 - W_2\left(e_2\right)\Bigr] \sin{2 f_2} - 
   e_2 W_2\left(e_2\right) \sin{3 f_2} \biggr\}, 
   \label{c60coe}\\
   \cC_6  & = &  -\cS_2^\prime  - \Phi_2 \sin{2 \omega_2} - \Psi_2 +
  \mathcal{M}_2 \left[ \mathcal{C}_2 - 5 \left(1+ \frac{2 e_2^2}{3}\right) - 
   \frac{1}{2} \left(e_2^2-\frac{2}{3} W_2(e_2)\right) \cos{2 \omega_2} \right], 
   \label{c6coe}\\
  \cS_6 & = & \phantom{-}\cC_2^\prime + \Phi_2 \cos 2\omega_2 + \cM_2 
  \left[\cS_2-\frac{1}{2}\left(e_2^2-\frac{2}{3}W_2\left(e_2\right)\right)
  \sin 2\omega_2\right], \label{s6coe} \\
   \cC_2^\prime &\!\!\!=\!\!\! & \frac{1}{2}\left(1+\frac{2e_2^2}{3}\right)
  \cos 2\phi_2 +\frac{3e_2}{2}\left(1-\frac{e_2^2}{6}\right)\cos\left(\phi_2+
  \omega_2\right)+  \frac{5e_2}{18}\cos\left(3\phi_2-\omega_2\right)
  +\frac{e_2^2}{24}\cos\left(4\phi_2-2\omega_2\right)+
  \frac{e_2^3}{4}\cos\left(\phi_2-3\omega_2\right), \label{coe1a} \\ 
 \cS_2^\prime &\!\!\!=\!\!\!& \frac{1}{2}\left(1+\frac{2e_2^2}{3}\right)
  \sin 2\phi_2 +\frac{3e_2}{2}\left(1-\frac{e_2^2}{6}\right)\sin\left(\phi_2+
  \omega_2\right)+ \frac{5e_2}{18}\sin\left(3\phi_2-\omega_2\right)
  +\frac{e_2^2}{24}\sin\left(4\phi_2-2\omega_2\right)- 
  \frac{e_2^3}{4}\sin\left(\phi_2-3\omega_2\right), \label{coe1b} \\
 \Phi_2 &\!\!\!=\!\!\!\!\!\!& \frac{1}{4}\left(\frac{95}{18}+e_2^2\right)W_2\left(
  e_2\right)-\frac{15}{8}\frac{e_2^2\eta_2^2}{\left(1+\eta_2\right)^2}-
  \frac{1}{3}\left[1+\frac{4\eta_2^3}{e_2^2}\ln\left(1-\beta_2^2\right)\right], 
  \label{coe1c} \\
 \Psi_2 &\!\!\!=\!\!\!& \frac{5e_2}{3}\left(4-2e_2^2-\frac{1}{2}W_2\left(e_2
  \right)\right)\sin f_2 + \frac{5}{3}\left(e_2^2-\frac{1}{2}W_2\left(e_2
  \right)\right)\sin 2 f_2 -\frac{5e_2}{18}W_2\left(e_2\right)\sin 3 f_2 .
  \label{coe1d}
\end{eqnarray}
As before, $\phi_2=\omega_2+f_2$ is the argument of latitude of the outer star
reckoned from the sky plane, $\eta_2=\sqrt{1-e_2^2}$ and $\beta_2=e_2/(1+\eta_2)$.
Note that $\Phi_2\propto e_2^2$ in the limit of small $e_2$.
Most importantly, $\cS_6^2\propto e_1^2$, which implies that the corresponding contribution 
to $\lambda^\pm_{16}$ in (\ref{con:6}) is of the order $e_1$ and higher.

\section{Auxiliary functions required for ETVs in Sect.~\ref{condition2}}\label{appf}
Here we provide the list of further auxiliary functions, and their derivatives,
needed for analytical formulas of ETVs in Sect.~\ref{condition2}. The primary
set reads
\begin{eqnarray}
 \cC_2 &\!\!\!=\!\!\!& \cos 2\phi_2 + e_2\cos\left(\phi_2+\omega_2\right)+
  \frac{e_2}{3}\cos\left(3\phi_2 -\omega_2\right) - \frac{1}{3}\,W_2
  \left(e_2\right)\cos 2\omega_2,  \label{LPquadruvara} \\
 \cS_2 &\!\!\!=\!\!\!& \sin 2\phi_2 + e_2\sin\left(\phi_2+\omega_2\right)+
  \frac{e_2}{3}\sin\left(3\phi_2-\omega_2\right)-  \frac{1}{3}\,W_2
  \left(e_2\right)\sin 2\omega_2,  \label{LPquadruvarb} \\ 
 \cC_3 &\!\!\! =\!\!\! & \left(1+\frac{e_2^2}{2}\right)\cos \phi_2 + 
  \frac{e_2}{2}\cos\left(2\phi_2-\omega_2\right)-\frac{e_2^2}{4}
  \cos\left(\phi_2-2\omega_2\right)+\frac{e_2^2}{12}\cos\left(3\phi_2-2\omega_2
  \right)-e_2\sin\omega_2\left(f_2-\ell_2\right)+\left[1+
  \frac{W_2\left(e_2\right)}{6}\right]\,e_2\cos\omega_2, \nonumber \\
  &\!\!\! \phantom{=}\!\!\! & \label{octC} \\  
 \cS_3 &\!\!\! =\!\!\! & \left(1+\frac{e_2^2}{2}\right)\sin \phi_2 +
  \frac{e_2}{2}\sin\left(2\phi_2-\omega_2\right)+\frac{e_2^2}{4}
  \sin\left(\phi_2-2\omega_2\right)+\frac{e_2^2}{12}\sin\left(3\phi_2-2\omega_2
  \right)+e_2\cos\omega_2\left(f_2-\ell_2\right)+\left[1+
  \frac{W_2\left(e_2\right)}{6}\right]\,e_2\sin\omega_2, \nonumber \\
  &\!\!\! \phantom{=}\!\!\! & \label{octS} \\ 
 \bar{\cC}_3 &\!\!\! =\!\!\! & \frac{1}{3}\left(1+\frac{e_2^2}{2}\right)
  \cos 3\phi_2 +  \frac{e_2}{2}\cos\left(2\phi_2+\omega_2\right)+ 
  \frac{e_2}{4}\cos\left(4\phi_2-\omega_2\right) +\frac{e_2^2}{4}
  \cos\left(\phi_2+2\omega_2\right)+\frac{e_2^2}{20}\cos\left(5\phi_2-
  2\omega_2\right) + \nonumber \\
  &\!\!\! \phantom{=}\!\!\!  & \frac{1}{60} W_3\left(e_2\right)\left(3+
  \frac{8\eta_2^2}{1+3\eta_2}\right)\, \cos3\omega_2,   \label{octCbar} \\ 
 \bar{\cS}_3 &\!\!\! =\!\!\! & \frac{1}{3}\left(1+\frac{e_2^2}{2}\right)
  \sin 3\phi_2 + \frac{e_2}{2}\sin\left(2\phi_2+\omega_2\right) + 
  \frac{e_2}{4}\sin\left(4\phi_2-\omega_2\right) +\frac{e_2^2}{4}
  \sin\left(\phi_2+2\omega_2\right)+ \frac{e_2^2}{20}\sin\left(5\phi_2-
  2\omega_2\right)+ \nonumber \\
  &\!\!\! \phantom{=}\!\!\!  & \frac{1}{60} W_3\left(e_2\right)\left(3+
  \frac{8\eta_2^2}{1+3\eta_2}\right)\, \sin3\omega_2, \label{octSbar} 
\end{eqnarray}
where the functions $W_k(e_2)$ are defined as
\begin{equation}\label{Wgen}
  W_k\left(e_2\right) = -\left(-e_2\right)^k\,\frac{1+k\eta_2}{\left(1+\eta_2
   \right)^k}.
\end{equation}
Each of them has a specific origin in one
of the generators contributing to $\cS$. For example, $(\cC_2,\cS_2)$ are
parts of $\bar{\cS}_3^2$ evaluated in Sect.~\ref{quad} and they have a
correspondence to similar functions introduced repeatedly in the past
literature starting from \citet{brown1936b}. Here we point out that the $P_2$-periodic
terms are equal to $(\cC,\cS)$ in Eq.~(7) of \citet{borko2015}. Most of the previous
literature misses though the last terms of secular nature. These originate from
$\langle\bar{\cS}_3^2\rangle$ part provided in (\ref{s32a}) and make use of the 
identity $e\,W_1+W_2+\frac{e}{3}W_3 = -\frac{1}{3}W_2$. Similarly, the
fundamental long-term octupole interaction generator $\cS_5^2$ contains
$(\cC_3,\cS_3;\bar{\cC}_3,\bar{\cS}_3)$ as its parts, and this translate them to
the resulting ETVs. Here again, they have their counterparts in
$(\cC_{21},\cS_{21};\cC_{23},\cS_{23})$ in Eq.~(A13) of \citet{borko2015},
again except for the secular parts.

The derivative $\partial \Lambda_{\rm etv}^\pm/\partial\ell_2$ in (\ref{lamder})
is trivial and does not need to be displayed in detail. This is because 
dependence on the phase angle of the outer orbit occurs in $\lambda_{13}^\pm$ needed here
always through the true anomaly $f_2$, with the only exception of $\cM_2=f_2-\ell_2+
e_2\sin f_2$ in which the mean anomaly $\ell_2$ also appears directly. As a
result we only need to recall $\partial f_2/\partial\ell_2=\eta_2\, (a_2/r_2)^2$,
providing $\partial \cM_2/\partial\ell_2=(a_2\eta_2/r_2)^3-1$ and
\begin{equation}
 \frac{\partial \cS_2}{\partial \ell_2} = 2\left(\frac{a_2\eta_2}{r_2}\right)^3
  \cos 2\phi_2, \qquad   \frac{\partial \cC_2}{\partial \ell_2} = -2
  \left(\frac{a_2\eta_2}{r_2}\right)^3 \sin 2\phi_2. \label{cs2der}
\end{equation}

\section{Mean orbital elements}\label{sec}
Having expressed the eclipse condition in terms of the mean elements, we need the 
information about their time dependence to find the eclipse epochs. Since the mean
elements are still not constants of motion (although they change on timescales much
longer than $P_1$ and $P_2$, typically years or more), and the intended high accuracy
of the ETVs requires the model of motion surpassing simple secular approximations 
(especially for compact triple systems), we have to resort to numerical integration.

The mean elements of the inner and outer orbits represent a solution of the secular problem 
discussed in \citet{bv2015}. The corresponding equations of motion derive from a secular 
Hamiltonian \citep[restricted here to the octupole interaction, while a higher-order 
contribution $\cK_9$ is provided by][]{bv2015}
\begin{equation}
 \cH = -\frac{k^2 m_1^\prime M_1}{2a_1} -\frac{k^2 m_2^\prime M_2}{2a_2} + \cK_6 +
  \cK_8,  \label{secham}
\end{equation}
with the normalized quadrupole and octupole interaction terms $\cK_6$ and $\cK_8$ given in 
(\ref{k2}) and (\ref{k3}), and the semimajor axes $a_j$ in relation to Delaunay momenta 
$L_j$ in (\ref{Ldef}) ($j=1,2$). The absence of mean anomalies $\ell_j$ in $\cH$ implies 
that the momenta $L_j$ (or semimajor axes $a_j$) are constant and the remaining orbital 
elements satisfy the secular system \citep[$j=1,2$, see also][]{rs2014}
\begin{eqnarray}
 \frac{d\vv{K}_j}{dt} & = & -\frac{1}{L_j}\left(\vv{e}_j\times \frac{\partial \cH}{\partial
  \vv{e}_j}+\vv{K}_j\times \frac{\partial \cH}{\partial \vv{K}_j}\right), \label{sec1}\\
 \frac{d\vv{e}_j}{dt} & = & -\frac{1}{L_j}\left(\vv{K}_j\times \frac{\partial \cH}{\partial
  \vv{e}_j}+\vv{e}_j\times \frac{\partial \cH}{\partial \vv{K}_j}\right), \label{sec2}\\
 \frac{d\ell_j}{dt} & = & \frac{\partial \cH}{\partial L_j}. \label{sec3}
\end{eqnarray}
In general, the system of equations (\ref{sec1}) to (\ref{sec3}) does not have an exact 
analytical solution and should be solved numerically. This appears to contradict the 
approach developed above, in which the periodic part of ETVs was determined analytically. 
However, a numerical solution of the secular system does not represent a major obstacle. 
This is because in absence of terms depending on orbital periods of the inner and outer 
systems, the timestep may be comfortably long and the solution CPU efficient.

In the case of coplanar systems analyzed in this paper, further trimming of the secular 
system of equations (\ref{sec1}) to (\ref{sec3}) allows identification of their optimum 
form and may offer insight into the solution. In what follows, we
provide a direct reduction of the system (\ref{sec1}) to (\ref{sec3}) to the
planar case.
\smallskip

\noindent{\it Coplanar secular dynamics. }In this case, orientation of the angular momenta 
$\vv{K}_j$ is constant in space. Restricting first to the quadrupole and octupole coupling, 
and using non-singular complex variables ${\bf z}_j=k_j+\imath h_j$, the core of the 
secular system consists of two coupled, nonlinear equations
\citep[compare with results in][]{lp2003}
\begin{equation}
  \frac{d{\bf z}_j}{dt} = -\frac{2\imath\,\eta_j}{L_j}\frac{\partial \cH}{\partial 
  \overline{{\bf z}}_j}, \label{zeq}
\end{equation}
with $j=1,2$, which up to the octupole $\cK_8$ level provides
\begin{eqnarray}
 \frac{d{\bf z}_1}{dt} &\!\!\!=\!\!\!& \phantom{-}\frac{3\imath}{8}n_2\frac{A_{\rm Q}
  \eta_1}{\eta_2^2}\Bigl\{2\left(\eta_2^2-3\sigma Q_{11}\right)\,{\bf z}_1 - \sigma 
  \left(4+3e_1^2\right)\,{\bf z}_2\Bigr\} , \label{secz1} \\
\frac{d{\bf z}_2}{dt} &\!\!\!=\!\!\!& -\frac{3\imath}{8}\varepsilon n_2\frac{A_{\rm Q}}
 {\eta_2^3}\Bigl\{\sigma\eta_2^2 \left(4+3e_1^2\right)\,{\bf z}_1 -\left[\eta_2^2 
 \left(2+3e_1^2\right)-5\sigma  \left(4+3e_1^2\right) Q_{11}\right]\,{\bf z}_2\Bigr\}, 
 \label{secz2}
\end{eqnarray}
with $\sigma = (5/8) (X_0-X_1) (a_1/a_2)$ and $Q_{11}=e_1e_2\cos(\omega_2-\omega_1)=
({\bf z}_1 \overline{{\bf z}}_2+{\bf z}_2 \overline{{\bf z}}_1)/2$, $e_1^2={\bf z}_1 
\overline{{\bf z}}_1$ (overline denoting complex conjugation). In the crudest 
approximation, when only quadrupole coupling is used, Eqs.~(\ref{secz1}) and (\ref{secz2}) 
have a simple solution ${\bf z}_j={\bf z}_j^{0}\,\exp\left(\imath\nu_j t\right)$. Both 
eccentricities $e_j$ are constant, and the apsidal precession frequencies are
\begin{equation} \label{aps1}
 \nu_1 = \frac{3}{4}\,\eta_1\,n_2 A_{\rm Q} , \quad \nu_2 = \frac{3\varepsilon}{8} 
  \frac{2+3e_1^2}{\eta_2}\, n_2 A_{\rm Q}.
\end{equation}
with $\varepsilon$ given by Eq.~(\ref{smfac}). When the octupole coupling is added and 
$e_1$ is assumed small, the generic dynamics of the $\vv{z}_2$ vector may still be 
approximated as before, but that of $\vv{z}_1$ becomes modified by a forcing effect of the 
outer orbit. In the linear approximation, this latter term reads $\vv{z}_1^{\rm forced}= 
(2\sigma/\eta_2^2)(\nu_1/(\nu_1-\nu_2))\,{\bf z}_2^{0}\,\exp\left(\imath\nu_2 t\right)$. 
A special situation occurs when the precession frequency of the inner and outer 
pericenter become identical (or close to each other; $\nu_1=\nu_2$). In that case, 
pericenter alignment ($\omega_2=\omega_1$) represents a particular solution for which 
${\bf z}_1=e_1\,\exp(\imath\nu t)$ and ${\bf z}_2=e_2\,\exp(\imath\nu t)$ with $e_1$ 
and $e_2$ constant. 
Choosing $e_2$, Eqs.~(\ref{secz1}) and (\ref{secz2}) represent two algebraic equations
for $e_1$ and $\nu$. For small $\varepsilon$ they yield $e_1\simeq 2\sigma e_2/
[\eta_2(\eta_2-\varepsilon)]$ and $\nu\simeq \frac{3}{4}\varepsilon e_2 n_2
A_{\rm Q}/\eta_2$ \citep[e.g.,][]{mardling2008}.
The main takeaway message is that a circular orbit for the inner binary is no longer a 
solution of the secular system, as the outer star necessarily triggers its eccentricity 
(thus $e_1\neq 0$). While useful for zero-order insights, dynamics of very compact systems 
require us to include higher-order secular couplings beyond the quadrupole and octupole in 
the right-hand sides of Eqs.~(\ref{secz1}) and (\ref{secz2}). For instance, the nonlinear 
quadrupole contribution, the secular potential $\cK_9$ determined in \citet{bv2015}, leads 
to $e_1$ excitation similar to that by the octupole, but now even for an equal-mass binary
(thus $\sigma=0$). Estimates of the secular solution for this extended model of coplanar 
triple systems were studied in \cite{georg2003,georg2009} using the analytical approach.

Once the secular system of Eqs.~(\ref{secz1}) and (\ref{secz2}) is solved, the remaining 
two equations of secular dynamics, for mean values of $\ell_1$ and $\ell_2$, can be solved 
in quadrature. For the analysis of ETVs, and also with regard to the typically small 
eccentricity of the inner binary, we replace $\ell_1$ with $\lambda_1=\ell_1+\omega_1$ and 
note that $d\omega_1/dt=\imath\,[\overline{{\bf z}}_1 (d {\bf z}_1/dt)-\vv{z}_1 
(d \overline{\bf z}_1/dt)]/(2e_1^2)$. Focusing here on $\lambda_1$ secular evolution, we 
note that the secular Hamiltonian (\ref{secham})
complemented by the $\cK_9$ nonlinear part \citep[see Eq.~(80) in][]{bv2015} yields
\begin{equation}
 \frac{d\lambda_1}{dt}= n_1-n_2 A_{\rm Q}\left[1+\frac{3e_1^2}{4} 
   \frac{2+\eta_1}{1+\eta_1}\right]+\frac{3}{2}\,n_2 A_{\rm Q}\,\frac{\sigma Q_{11}}
  {\eta_2^2}\frac{6+5\eta_1+\frac{9e_1^2}{4}\left(2+\eta_1\right)}{1+\eta_1}-\frac{15}
  {64}\,n_2 A_{\rm Q}^2\,e_1^2 \frac{4\eta_1^2+7\eta_1+
  1}{1+\eta_1}\,\frac{5+\eta_2}{(1+\eta_2)^2}\, A \; , \label{secl1}
\end{equation}
where 
\begin{equation}
 A = 5\left(1+\eta_2\right)\eta_2^2 +e_2^2 \frac{5+10\eta_2+3\eta_2^2}
  {5+\eta_2}\Bigl[5+\cos\left(2\omega_1-2\omega_2
   \right)\Bigr]\, . \label{afu}
\end{equation}
Since both eccentricities $e_1$ and $e_2$ are secularly preserved at the quadrupole level, 
the corresponding terms on the first line on the right-hand side of (\ref{secl1}) would 
also be constant and would lead to only a tiny modification of the long-term eclipse rate 
(the sum of the first two terms on the right-hand side of Eq.~(\ref{secl1}) being the 
frequency denoted $\bar{n}_1$ in Eqs.~(\ref{ans4}) to (\ref{ans6})). As a result, periodic 
effects contributing to $\delta\Lambda$ in 
Eqs.~(\ref{ans4}) to (\ref{ans6}) therefore arise when the higher-order interactions
such as $\cK_8$ or $\cK_9$ are included (the last two lines in Eq.~\ref{secl1}).
Each of them is a leading representative of a certain class of triples.

For equal-mass binaries ($m_0=m_1$), or systems not too different from this condition,
the role of octupole interaction is suppressed since $\sigma=0$ (or $\sigma\ll 1$).
The principal contribution to $\delta\Lambda$ follows from the quadrature of
the last term in (\ref{secl1}). Due to the secular nature of the variation, 
the corresponding slow frequency $\nu_1\sim n_2 A_{\rm Q}$ (Eq.~\ref{aps1}) 
in the denominator of $\delta\Lambda$ produces an amplification effect. However, 
the final contribution to ETVs remains of the order $\delta\Lambda\propto 
e_1^2 A_{\rm Q}$. This is typically a small effect (Sect.~\ref{exam}).

In the case of unequal-mass binaries, the octupole term in (\ref{secl1}) 
gets activated (this is especially important in the limit $m_1\ll m_0$ in 
exoplanet studies). The potential contribution of the nonlinear part of
the mean longitude in orbit $\lambda_1$ is now larger, namely
$\delta\Lambda\propto \sigma\, e_1e_2$. Given $\sigma \sim (n_2/n_1)^{2/3}$,
we have $\delta\Lambda\sim ((m_0-m_1)/M_1)(n_2/n_1)^{2/3}\,e_1 e_2$. Although
this estimate provides a hint, it is a matter of case by case check to evaluate
the role of $-\delta\Lambda/\bar{n}_1$ among other ETV contributions.

\section{Coplanar and retrograde configuration of the system}\label{appa}
Throughout the main text, we implicitly assumed prograde sense of motion
of the third star in the system, thus ${\bf K}_1$ and ${\bf K}_2$ vectors
collinear, with ${\bf K}_1\cdot{\bf K}_2=\eta_1\,\eta_2$. This conforms
to the commonly adopted hypothesis of the formation of compact triple systems
in a protostellar disk. The purpose of this Appendix is to briefly summarize
how our results would transform in the hypothetical case of coplanar triple
systems in which the third star moves in a retrograde sense, therefore
${\bf K}_1\cdot{\bf K}_2=-\eta_1\,\eta_2$. The case of a general, noncoplanar configuration
is left to future work.

The results of ETVs in Sect.~\ref{condition2} still hold valid, but the inverse
direction of ${\bf K}_2$ requires a change of sign in certain terms. These rules could
be summarized as follows: (i) in $\lambda^\pm_{13}$ (Eq.~\ref{lampm13}) $\cC_2
\rightarrow -\cC_2$, (ii) in $\lambda^\pm_{15}$ (Eq.~\ref{lampm15}) $\cC_3\rightarrow -
\cC_3$ and $\bar{\cC}^s_3\rightarrow -\bar{\cC}^s_3$, (iii) in $\lambda^\pm_{16k1}$ 
(Eq.~\ref{lampm16}) $\sin 2\phi_2\rightarrow -\sin 2\phi_2$, (iv) in  $\lambda^\pm_{16k2}$ 
(Eq.~\ref{lampm16}) $\cC_{60} \rightarrow - \cC_{60}$ and $\cC_6 \rightarrow - \cC_6$, (v) 
in  $\lambda^\pm_{16k3}$ and $\lambda^\pm_{16k4}$  (Eq.~\ref{lampm16}) $\cC_2 \rightarrow 
- \cC_2$.

A comparison of the synthetic and analytic ETVs for triple systems denoted
case~1 to case~3 in the main text (Sect.~\ref{equal} and \ref{nonequal}), but
now with a reverted (retrograde) motion of the third components is shown
in Figs.~33 to 39 of the supplementary material mentioned in the data availability section. 

\section{Tidal interaction of the stars in the binary}\label{appb}
Dynamics of binaries in compact triples may require to include their mutual tidal 
interaction. In
this Appendix we briefly comment on extension of our results for ETVs, which assumed only 
gravitational effects between stars modeled as point masses \citep[see also a more thorough 
analysis in][]{borko2007}. For simplicity, we consider the most basic approach of 
equilibrium 
tide \citep[e.g.,][]{sterne1939,sod1984}, which remains conservative (the mean semimajor axis 
$a^*_1$ of the binary is constant). Taking first into account deformation induced by the second
component in the binary, the interaction potential energy in quadrupole approximation is expressed as 
\begin{equation}
 {\cal U}_{\rm tid}\left({\bf r}_1\right)=-k^2\frac{m_0m_1}{r_1}\,\left(\frac{a_1}{r_1}\right)^5
  D_t ,\label{pott}
\end{equation}
where
\begin{equation}
 D_t = k^{(2)}_0\frac{m_1}{m_0}\left(\frac{R_0}{a_1^*}\right)^5+ k^{(2)}_1\frac{m_0}{m_1}
  \left(\frac{R_1}{a_1^*}\right)^5 , \label{dtid}
\end{equation}
with $R_0$ and $R_1$ radii of the respective star, and $k^{(2)}_0$ and $k^{(2)}_1$ their apsidal 
motion constants depending on stellar structure models \citep[see, e.g.,][]{claret1995,tetal2010}.

The generator $\cS_{\rm tid}$ of the transformation between the osculating and mean orbital elements 
of the binary is given by
\begin{equation}
 \cS_{\rm tid} = \frac{1}{n_1}\int \left({\cal U}_{\rm tid}-\langle {\cal U}_{\rm tid}\rangle_1\right)
  \,d\ell_1, \label{tidgen}
\end{equation}
expressed here to the first power in the small parameter $D_t$. A straightforward algebra yields
\begin{equation}
 \cS_{\rm tid} = -\frac{L_1D_t}{\eta_1^9}\biggl[\left(1+3e_1^2+\frac{3e_1^4}{8}\right)\left(f_1-
  \ell_1\right)+4e_1\left(1+\frac{3e_1^2}{4}\right)\sin f_1+\frac{3e_1^2}{2}\left(1+\frac{e_1^2}{6}
  \right)\sin 2f_1+ \frac{e_1^3}{3}\sin 3f_1 + \frac{e_1^4}{32}\sin 4f_1\biggr]. \label{tidgen1}
\end{equation}
Substituting $\mathcal{S}_{\rm tid}$ to Eqs.~(\ref{order3}) and (\ref{con:3}), we estimate 
the 
leading contribution to ETVs
\begin{equation}
 \bar{n}_1\delta t^\pm_{\rm tid} = \mp 3 D_t k_1 + O(e_1^2). \label{tidetv}
\end{equation}
Given the steep dependence $D_t\propto (R/a_1^\ast)^5$ on the semimajor axis of the binary,
ETVs by (\ref{tidetv}) are typically small in well separated systems (their amplitude would 
be less than a second in examples given in Sect.~\ref{exam}).

Similarly, the apsidal precession
\begin{equation}
 \frac{d\omega_1}{dt} = 15\,n_1D_t + O(e_1^2), \label{apstid}
\end{equation}
and the mean longitude frequency 
\begin{equation}
 \frac{d\lambda_1}{dt} = n_1\left(1-2D_t\right) + O(e_1^2), \label{longtid}
\end{equation}
contributions are both small for detached systems used in Sect.~\ref{exam}. 
Nevertheless, the periapse drift may be of importance for specific stellar systems.

For completeness, we also provide results for the effect of quadrupole part due to 
rotational deformation \citep[e.g.,][]{sterne1939,sod1984}
\begin{equation}
 {\cal U}_{\rm rot}\left({\bf r}_1\right)=-k^2\frac{m_0m_1}{r_1}\,\left(\frac{a_1}
  {r_1}\right)^2 D_r ,\label{potr}
\end{equation}
where
\begin{equation}
 D_r = \frac{M_1}{3n_1^2}\left[k^{(2)}_0\frac{\Omega_0^2}{m_0}\left(\frac{R_0}
 {a_1^*}\right)^5+ k^{(2)}_1\frac{\Omega_1^2}{m_1}\left(\frac{R_1}{a_1^*}\right)^5\right] .
 \label{drot}
\end{equation}
The corresponding generating function $\mathcal{S}_{\rm rot}$ reads
\begin{equation}
  \cS_{\rm rot} = -\frac{L_1D_r}{\eta_1^3}\biggl(f_1-\ell_1+e_1\sin f_1\biggr), 
  \label{rotgen1}
\end{equation}
and the associated ETVs are
\begin{equation}
 \bar{n}_1\delta t^\pm_{\rm rot} = \mp \frac{3}{2} D_r k_1 + O(e_1^2), \label{tidetv1}
\end{equation}
sufficiently small  to be safely neglected. The same applies to the contribution
to the apsidal precession
\begin{equation}
 \frac{d\omega_1}{dt} = 3\,n_1D_r + O(e_1^2), \label{apsrot}
\end{equation}
and the mean longitude frequency
\begin{equation}
 \frac{d\lambda_1}{dt} = n_1\left(1-2D_r\right) + O(e_1^2). \label{longtid1}
\end{equation}

\end{appendix}

\end{document}